\documentclass{elsarticle}
\usepackage[utf8]{inputenc}
\usepackage{xurl}
\usepackage{amsmath}
\usepackage{amssymb}
\usepackage{graphicx}
\usepackage{float}
\usepackage{chngcntr}
\usepackage{etoolbox}
\usepackage{booktabs}
\usepackage{array}
\usepackage{adjustbox}
\newcolumntype{L}[1]{>{\raggedright\arraybackslash}p{#1}}
\usepackage{multicol}
\usepackage{multirow}
\usepackage{framed}
\usepackage{longtable}
\usepackage[a4paper, total={6in, 8in}]{geometry}
\usepackage{algorithm}
\usepackage{algpseudocode}

\usepackage[table]{xcolor}

\title{Modeling Household-Level Effects of Demand Response in District-Heated Multi-Apartment Buildings}

\author[esel]{Reda El Makroum\corref{cor1}}
\ead{reda.el.makroum@tuwien.ac.at}

\author[esel]{Lukas Kranzl}
\ead{lukas.kranzl@tuwien.ac.at}

\address[esel]{Energy System Economics Lab, Institute of Net-Zero Energy Systems, Technische Universit\"at Wien, Gu{\ss}hausstra{\ss}e 25-29/E370-3, 1040 Vienna, Austria}
\cortext[cor1]{Corresponding author. Email: reda.el.makroum@tuwien.ac.at}

\usepackage[hidelinks]{hyperref}

\begin{document}

\maketitle

\enlargethispage{1.4in}
\section*{Abstract}

Through demand response, district heating operators can reduce costs by using buildings as thermal storage. The effect of this lever on different types of households, and the fair sharing of cost savings, are not yet well understood. This paper develops a framework that couples a resistance-capacitance model of a multi-apartment building, verified against EnergyPlus, with the supply cost of the operator and the comfort and daily routines of its residents. We use it to simulate a municipal building with 16 apartments in Vienna, before and after renovation, with time-use diaries of 990 households. The operator can cap the supply temperature at the substation, or use smart valve heads to shed or shift load. Over two of the coldest weeks of 2026, shifting reduces the heat cost the most, by 16\% in the original and 47\% in the renovated building. After renovation, however, the cap alone avoids 56\% of the heat used during events, compared with 11\% before, without smart valve heads. We then share the cost reduction with residents through two tariffs and two rebates. On a flat tariff, working singles lose the least comfort under shedding but save about 30\% more than retired couples. A dynamic tariff reduces this gap to 10\% or less, and only a rebate in proportion to comfort loss reverses it. We conclude that a dynamic tariff combined with such a comfort rebate is the fairest way to share the savings.

\textbf{Keywords:} District Heating, Demand Response, Thermal Comfort, Heat Tariffs, Fairness

\bigskip
\noindent\includegraphics[width=\textwidth]{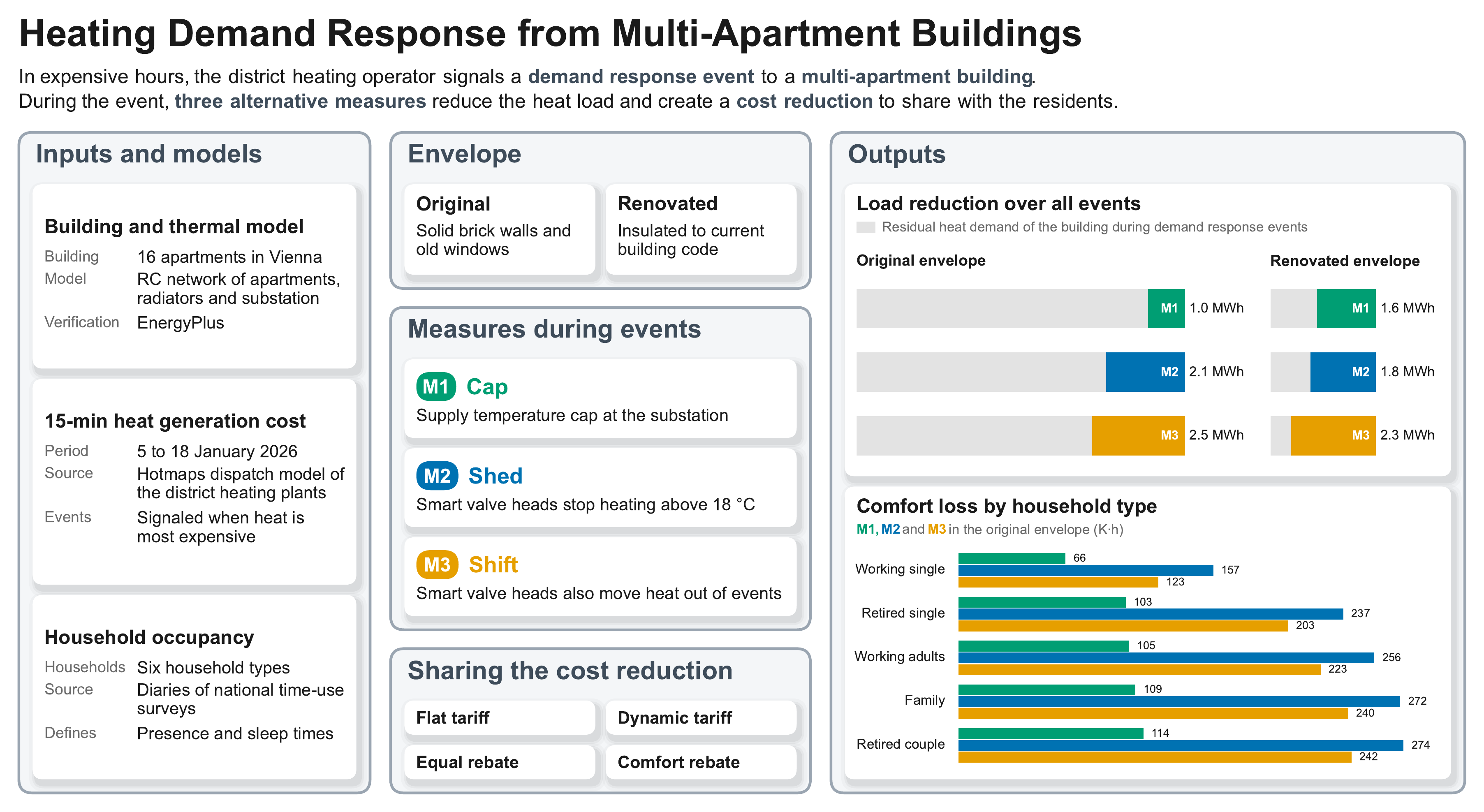}

\section{Introduction}\label{sec:Introduction}

District heating makes up approximately 10\% of the global heat supply of buildings, with around 90\% of this supply still generated from fossil fuels today \cite{iea_district_heating_2025}. Decarbonizing this supply is closely linked to the peak load, which is typically covered by expensive boilers fired with gas or oil \cite{levihn_cobenefits_2016}. Reducing this peak therefore lowers the cost of heat, and can shut down some of these boilers altogether. To this end, district heating operators shave the peak with thermal energy storage (e.g., in tanks or boreholes) \cite{sadeghi_borehole_2024}. To reduce the peak further, they can also use the supplied buildings as storage. With smart control, an operator can for instance limit the heat supply of a building at the substation during the hours in which heat is most expensive, and rely on the heat stored in the envelope to keep the indoor temperature in an acceptable range. They could also predict when heat will be most expensive and pre-heat before then, so the building stays warm for longer once the heat supply is reduced. The buildings on a network thus become part of the storage portfolio of an operator, who can use them through demand response (DR) \cite{hayati_case_2022}.

Such measures have been proven to reduce district heating peak load and operation cost \cite{alakotila_field_2020, vanderzwan_operational_2020, guelpa_demandresponse_2021}. The impact on the residents of the controlled buildings, however, is often missing from the discussion. Although DR benefits the operator, the residents are the ones who feel its effects day to day. Understanding the impact of such measures on their comfort is therefore essential. Moreover, as DR is only reliable if the residents do not override the control settings, it is also important to think about how the cost savings can be passed on to them. They are more likely to accept such measures when they see a benefit for themselves \cite{christensen_mixed_2022}. To the best of our knowledge, these interconnected aspects have not been studied together. The objective of this paper is therefore to bring them together by developing a framework that jointly models the thermal behavior of a multi-apartment building with the supply cost of a district heating operator and the comfort and daily routines of its residents.

We apply the framework to a municipal housing building in Vienna, a city that owns both an extensive district heating network \cite{wien_energie_owner} and a large stock of social housing. Such measures are therefore within reach in practice, as one owner stands behind both the heat supply and the buildings. As a public owner, the City also has a strong incentive to put its residents first. This makes Vienna a fitting place to study both sides together.

For this building, in its original and its renovated state, we evaluate three DR measures in the hours in which gas peak boilers set the heat generation cost. Capping lowers the supply temperature of the whole building at its substation. Shedding turns down the radiators inside the apartments, and shifting also pre-heats the apartments before these hours. We then compare four schemes for sharing the resulting cost reduction with the residents, by household type and by the position of the apartment in the building (e.g., in the center, the edge, or at a corner). In doing so, we also show how the measures differ from each other, and how the choice of a measure affects the households.

\subsection{Related Work}

Most studies of DR in district heating focus on how much heat the buildings can store for the system. In a pilot test, Kensby et al. \cite{kensby_potential_2015} shifted the heat supply of five multi-family buildings by lowering and raising the supply temperature at their substations, and measured only small changes in the indoor temperature. Agner et al. \cite{agner_databased_2024} compared shifting with a limit on the flow rate of substations, in terms of the peak flow rate of a network. At the scale of a city, Romanchenko et al. \cite{romanchenko_impacts_2021} added the thermal mass of the buildings as a storage to the optimization of the district heating supply. In all three studies, a building is one storage for the system.

How long a building can go with less heat depends on its envelope. Le Dr\'eau and Heiselberg \cite{le_dreau_energy_2016} raised and lowered the setpoints of a poorly insulated building and of a passive house, and found that the two need different control strategies. Dominkovi\'c et al. \cite{Dominkovic.2018} cut off the heat supply of houses on district heating, with and without preheating, and the periods without heat were longer in the newer, better insulated houses. Both studies compare single-family houses of different ages, and neither follows one building through its renovation.

How much a measure affects a household depends on when its members are at home and on where its apartment is in the building. Studies of DR in district heating usually protect comfort with one temperature range for all participants \cite{resch_managing_2026}. Foteinaki et al. \cite{Foteinaki.2020} simulated a low-energy multi-apartment building on district heating with setpoints that follow the heat production cost of the city. Its apartments are single thermal zones with the same schedule of internal gains (the heat from occupants and appliances) and the same setpoints, and thus all represent the same average household. The study reports comfort for one top-corner apartment, the most exposed of the building. It also notes that the residents would need a monetary incentive, and leaves this incentive outside the model.

Such an incentive can come from the cost reduction of the operator. Cai et al. \cite{cai_demand_2018} scheduled the substations of a network a day ahead against the marginal cost of the operator, and noted that the resulting cost reduction could serve as an incentive for the end users. Mokhtari et al. \cite{mokhtari_methodological_2025} designed a day-ahead dynamic heat price for the buildings of a residential neighborhood, which lowered their heat costs compared with a flat price. Lygnerud and Yang \cite{lygnerud_price_models_2024} tested price models for flexibility in district heating, with the building owner as the customer. These studies stop at the customer of the operator (a substation, a building or its owner), and none of them explores dividing the cost reduction among the households of a building.

Most closely related to our work is the study of Suhonen et al. \cite{suhonen_energy_2023}, who simulated buildings on district heating, among them an apartment building, under a price-based control of the room setpoints, with and without a limit on the heating power at the substation. Their study treats the building as one customer, with one occupancy and with savings that go to its owner. We go beyond this by comparing capping, shedding and shifting as separate measures, in the same building before and after its renovation, and by following their effect on the comfort and the bills of individual households. Table \ref{tab:literature} compares our work with related studies on DR from buildings.

\begin{table}[H]
\centering
\footnotesize
\caption{Comparison with Related Studies on Demand Response from Buildings. The symbols \checkmark, (\checkmark) and -- denote addressed, partly addressed and unaddressed aspects. All studies consider buildings in district heating, except for Le Dr\'eau and Heiselberg, who do not limit their analysis to one heat source.}
\label{tab:literature}
\begin{tabular*}{\linewidth}{@{\extracolsep{\fill}}lcccccc@{}}
\toprule
 & & & & & Household & Benefit \\
Study & Capping & Shedding & Shifting & Renovation & heterogeneity & sharing \\
\midrule
Kensby et al. \cite{kensby_potential_2015} & (\checkmark) & -- & \checkmark & -- & -- & -- \\
Cai et al. \cite{cai_demand_2018} & -- & -- & \checkmark & -- & -- & (\checkmark) \\
Romanchenko et al. \cite{romanchenko_impacts_2021} & -- & (\checkmark) & \checkmark & -- & -- & -- \\
Agner et al. \cite{agner_databased_2024} & \checkmark & -- & \checkmark & -- & -- & -- \\
Le Dr\'eau and Heiselberg \cite{le_dreau_energy_2016} & -- & \checkmark & \checkmark & (\checkmark) & -- & -- \\
Dominkovi\'c et al. \cite{Dominkovic.2018} & -- & \checkmark & \checkmark & (\checkmark) & -- & -- \\
Foteinaki et al. \cite{Foteinaki.2020} & -- & \checkmark & \checkmark & -- & -- & -- \\
Suhonen et al. \cite{suhonen_energy_2023} & (\checkmark) & (\checkmark) & \checkmark & -- & -- & (\checkmark) \\
\midrule
\textbf{This work} & \checkmark & \checkmark & \checkmark & \checkmark & \checkmark & \checkmark \\
\bottomrule
\end{tabular*}
\end{table}

\subsection{Research Questions and Contributions}

As summarized in Table \ref{tab:literature}, prior studies have established how much heat buildings can store for a district heating system, through measures at the substation and through the setpoints of the rooms. However, they evaluate these measures for a building as a whole. They rarely compare capping, shedding and shifting in the same building, or the same building before and after renovation. The residents appear as one average household and one customer. These studies therefore leave open how a measure affects the individual households of a building, and what these households receive in return. To address these gaps, we formulate the following research questions:

\begin{enumerate}
    \item How much can DR measures reduce the heat load of a multi-apartment building and the heat cost of its district heating operator, and how do building renovation and the daily routines of the residents change these reductions?
    \item How does the comfort loss under these measures differ between types of households?
    \item How can the district heating operator share the cost reduction among residents to compensate them for different amounts of lost comfort?
\end{enumerate}

In answering these research questions, this work makes the following three contributions to the literature on DR in district heating:

\begin{itemize}
    \item We develop a framework that represents every apartment of a multi-apartment building on district heating with its own household, based on time-use diaries, and verify its resistance-capacitance (RC) model against EnergyPlus.
    \item We quantify the effect of three DR measures (capping, shedding and shifting) on the heat load and cost of the operator and on the comfort of different types of households, in the same building before and after its renovation.
    \item We trace how the cost reduction of the district heating operator reaches the residents under four sharing schemes (two tariffs and two rebates), by household type and by the position of the apartment in the building, and show which schemes compensate households for their lost comfort.
\end{itemize}

The remainder of this paper is structured as follows. Section \ref{sec:Methodology} presents the methodology, Section \ref{sec:CaseStudy} describes the case study, and Section \ref{sec:Results} reports the results. Section \ref{sec:Discussion} discusses their implications and limitations, and Section \ref{sec:Conclusion} presents the conclusions and directions for future work.

\section{Methodology}\label{sec:Methodology}

Our framework evaluates heating flexibility in a multi-apartment building connected to a district heating network, from the physics of the building to the costs and comfort of its residents. We first model the building, with its thermal behavior, a verification against EnergyPlus and its heating system (Sections \ref{sec:ThermalModel}--\ref{sec:HeatingSystem}). We then add the residents, whose time-use diaries define when they are at home (Section \ref{sec:Behavior}). Finally, we define the DR events and measures of the operator, the schemes for sharing the cost reduction and the evaluation metrics (Sections \ref{sec:PriceEvents}--\ref{sec:Metrics}). \ref{app:nomenclature} gives the nomenclature.

\subsection{Zone Thermal Model}\label{sec:ThermalModel}

\begin{figure}[H]
\centering
\includegraphics[width=\textwidth]{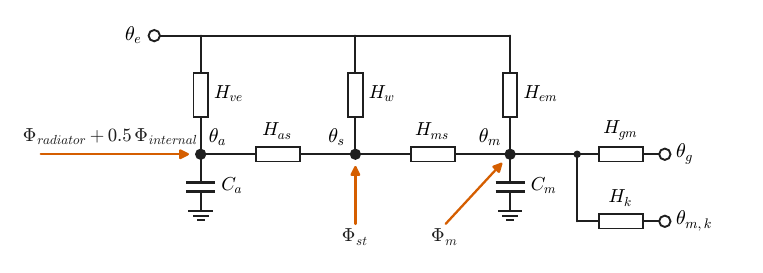}
\caption{Resistance-capacitance network of one zone, with the conductances and heat capacities of Eqs. \eqref{eq:mass_node}--\eqref{eq:surface_node} and the heat gains as arrows.}
\label{fig:model}
\end{figure}

We represent each apartment by two thermal zones, a day zone (living room) and a night zone (bedroom), and each zone by a lumped RC network following the simple hourly method of ISO 13790:2008 \cite{iso_13790_2008}. ISO 52016-1:2017 has since replaced this standard with a more detailed hourly method, which models the walls, roof, floor and windows of a zone separately \cite{iso_52016_1_2017}. We keep the simple hourly method because it describes the thermal mass of a zone with a single temperature. The model of a building with many apartments therefore stays small, and the same equations serve both the simulation of the building and the optimization of the heating plans (Section \ref{sec:Shifting}). Our implementation starts from the open-source 5R1C model of RC\_BuildingSimulator \cite{jayathissa_optimising_2017} and extends it in four ways. First, we add a small heat capacity to the air node, turning each zone into a 5R2C network. Second, we split each apartment into a day and a night zone. Third, we couple the apartments of a building into a grid through party walls and floor slabs (Section \ref{sec:BuildingModel}). Fourth, we connect each zone to a radiator supplied by the building's water loop (Section \ref{sec:HeatingSystem}). The network of a zone has three temperature nodes, the indoor air $\theta_a$, the internal surfaces $\theta_s$ and the thermal mass $\theta_m$ (Figure \ref{fig:model}). The heat balances of each zone are:

\begin{flalign}
&C_{m} \frac{d\theta_{m}}{dt} = H_{ms} (\theta_{s} - \theta_{m}) + H_{em} (\theta_e - \theta_{m}) + H_{gm} (\theta_g - \theta_{m}) + \sum_{k \in \mathcal{N}} H_k (\theta_{m,k} - \theta_{m}) + \Phi_{m} && \label{eq:mass_node} \\
&C_{a} \frac{d\theta_{a}}{dt} = H_{as} (\theta_{s} - \theta_{a}) + H_{ve} (\theta_e - \theta_{a}) + 0.5\,\Phi_{internal} + \Phi_{radiator} && \label{eq:air_node} \\
&\theta_{s} = \frac{H_{ms}\,\theta_{m} + H_{as}\,\theta_{a} + H_{w}\,\theta_e + \Phi_{st}}{H_{ms} + H_{as} + H_{w}} && \label{eq:surface_node}
\end{flalign}

where $C_{m}$ and $C_{a}$ are the heat capacities of the mass and air nodes, $\theta_e$ is the outdoor temperature, $\theta_g$ is the ground temperature, $H_{ms}$ and $H_{as}$ connect the surface node to the mass and air nodes, $H_{em}$ and $H_{gm}$ connect the mass node to the outdoor air and the ground through the opaque envelope, $H_{w}$ is the window conductance, $H_{ve}$ is the ventilation conductance, $H_k$ couples the mass node to that of neighboring zone $k \in \mathcal{N}$ (Section \ref{sec:BuildingModel}), $\Phi_{internal}$ are the internal gains from occupants and appliances (Section \ref{sec:Behavior}), $\Phi_{radiator}$ is the heat output of the zone's radiator (Section \ref{sec:HeatingSystem}), and $\Phi_{m}$ and $\Phi_{st}$ are the heat flows injected at the mass and surface nodes. Since the surface node has no heat capacity, its heat flows balance at every instant, and Eq. \eqref{eq:surface_node} gives its temperature as the conductance-weighted mean of the mass, air and outdoor temperatures, raised by the gains it receives. We evaluate thermal comfort on the operative temperature $\theta_{op} = 0.3\,\theta_{a} + 0.7\,\theta_{s}$, the weighting that ISO 13790 uses.

The conductances follow ISO 13790 from the geometry and the envelope of each zone. The zone also receives solar gains through its windows and its opaque envelope. \ref{app:params} gives the equations of the conductances and the solar gains, including the split of the gains between the mass and the surfaces.

\subsection{Building Thermal Model}\label{sec:BuildingModel}

We model a building as a grid of $N_c$ apartments per story and $N_s$ stories, giving $N = N_c N_s$ apartments. An apartment spans the full depth of the building. Its day zone takes the front facade and its windows, its night zone the back facade and its windows, and all other surfaces of the apartment split between the two zones in proportion to their floor areas. Zones exchange heat with their neighbors through their mass nodes. Inside an apartment, the day and night zones couple through the internal partition wall, with $H_k = H_{dn}$ and the door between them closed. Between apartments, zones of the same type couple horizontally through party walls, with $H_k = U_{pw} A_{pw}$, and vertically through floor slabs, with $H_k = h_{sl} A_f$, where $A_{pw}$ is the party wall area of the zone and the slab spans its floor area $A_f$. A zone's position in the grid therefore decides which of its surfaces face the outdoors. All zones lose heat through their facades, while an exterior side wall faces the outdoor air only in the first and last apartment of a story, the roof only on the top story and the floor only on the ground story. All other surfaces face heated neighbors. With these rules, the number of apartments per story and of stories, the apartment floor area and story height and the envelope parameters fully specify a building, so the same model represents buildings of any size.

For a building with $N$ apartments, the balances form a linear system with $4N$ states, the mass and air temperatures of its $2N$ zones, once the surface temperatures are eliminated. We integrate this system with the Crank-Nicolson scheme at a 1-min step, solving all zones of the building together so that heat flows between apartments within each step. Control decisions and all reported results use 15-min intervals. Table \ref{tab:thermal_params} lists the parameter values for the case study.

\subsection{Model Verification}\label{sec:Verification}

\begin{figure}[H]
\centering
\includegraphics[width=0.6\textwidth]{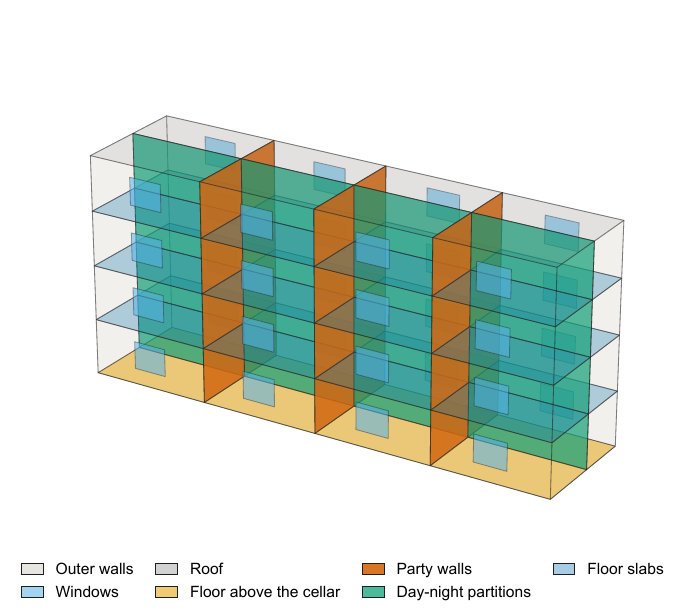}
\caption{EnergyPlus model of the case study building, with the outer shell transparent. The 16 apartments form 32 zones.}
\label{fig:eplus}
\end{figure}

To verify the thermal model, we developed the case study building of Section \ref{sec:CaseBuilding} in EnergyPlus \cite{crawley_energyplus_2001}, a detailed building simulator that resolves every wall layer and surface and has served as the reference for the hourly method of ISO 52016-1 \cite{ballarini_methodology_2020}. The EnergyPlus model (Figure \ref{fig:eplus}) represents the 16 apartments as 32 zones with the same geometry and envelope as our thermal model and uses the same typical-year weather for Vienna \cite{lawrie_tmyx_2022}. Both models heat every zone ideally to an operative temperature of 20~$^\circ$C over the heating season from October to April, with the heating capacity of each zone limited to 1.15 times its design heat loss. For the original and the renovated building, we compare the two models in three tests, the heating-season heat demand with and without solar gains, the cool-down of the building during a 72-h heating outage in January (\ref{app:eplus}), and the hourly heat load over the study period of the case study.

The cross-check led us to adopt the envelope link of ISO 13790. We also used heating outages of the original building in EnergyPlus to calibrate the thermal mass and the slab coupling $h_{sl}$ of our model (\ref{app:eplus}). We keep these parameters for the renovated building without calibrating them again, so its tests are independent of the calibration.

With these changes, our thermal model reproduces the heating-season heat demand of EnergyPlus for the original building within 3.9\% without solar gains and within 2.2\% with them (Table \ref{tab:eplus}). With solar gains, the hourly heat demand of the two models differs by 1.7~kW on average, 5.6\% of the mean hourly heat demand in EnergyPlus, and the hourly CV(RMSE) is at most 7.0\% in both tests. Both the bias and the CV(RMSE) are within the bands of ASHRAE Guideline 14 for hourly data, $\pm$10\% for the bias and 30\% for the CV(RMSE) \cite{ashrae_guideline14_2014}. Individual apartments agree within 6.9\%, with the largest gaps on the ground and top floors. For the renovated building, our thermal model reproduces the heat demand within 1.4\% without solar gains and within 0.2\% with them. The hourly CV(RMSE) with solar gains rises to 16.2\%, as the renovated building needs less than a third of the heat. The mean hourly difference itself falls to 1.1~kW.

\begin{table}[H]
\centering
\small
\caption{Heat Demand of Our Model and EnergyPlus over the Heating Season from October to April, with Solar Gains. The mean hourly difference is the mean of the absolute difference between the hourly heat demand of the two models, with its share of the mean hourly heat demand in EnergyPlus.}
\label{tab:eplus}
\begin{tabular}{@{}lrrrr@{}}
\toprule
Building & Our model (MWh) & EnergyPlus (MWh) & Difference & Mean hourly difference (kW) \\
\midrule
Original & 154.3 & 157.8 & $-2.2$\% & 1.7 (5.6\%) \\
Renovated & 47.2 & 47.1 & $+0.2$\% & 1.1 (11.7\%) \\
\bottomrule
\end{tabular}
\end{table}

After 24~h without heating, the mean operative temperature in our thermal model differs from that in EnergyPlus by 0.13~K in the original and by 0.15~K in the renovated building (Table \ref{tab:eplus_outage}). In the first 4~h, our model cools the renovated building by 1.4~K and EnergyPlus by 1.7~K. Over the 72~h, the hourly temperatures of the two models differ by at most 0.7~K in both buildings. Our model therefore reproduces both the heat losses and the cool-down on which DR relies.

\begin{table}[H]
\centering
\small
\caption{Mean Operative Temperature of the Building after a Heating Outage ($^\circ$C)}
\label{tab:eplus_outage}
\begin{tabular}{@{}lrrrrrr@{}}
\toprule
 & \multicolumn{3}{c}{Original} & \multicolumn{3}{c}{Renovated} \\
\cmidrule(lr){2-4}\cmidrule(lr){5-7}
Time without heating & Our model & EnergyPlus & Difference & Our model & EnergyPlus & Difference \\
\midrule
4 h & 15.80 & 15.63 & $+0.17$ & 18.57 & 18.27 & $+0.30$ \\
24 h & 12.06 & 11.93 & $+0.13$ & 17.15 & 17.00 & $+0.15$ \\
72 h & 6.33 & 6.63 & $-0.30$ & 14.41 & 14.77 & $-0.36$ \\
\bottomrule
\end{tabular}
\end{table}

\begin{figure}[H]
\centering
\includegraphics[width=\textwidth]{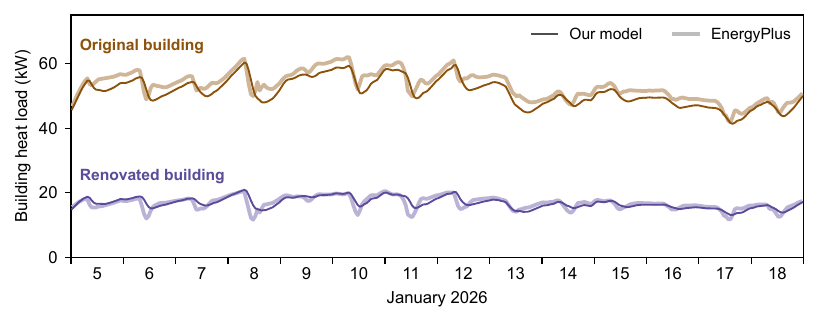}
\caption{Hourly heat load of the original and the renovated building in our thermal model and in EnergyPlus from 5 to 18 January 2026, with both models heating every zone ideally to 20~$^\circ$C. Our model follows the load of EnergyPlus over the whole period in both buildings, 3.6\% below it on average in the original building.}
\label{fig:eplus_load}
\end{figure}

For the third test, we ran both models with the weather of the two weeks from 5 to 18 January 2026 that our case study covers, and without an outage. Our thermal model follows the hourly heat load of EnergyPlus over the whole period (Figure \ref{fig:eplus_load}). In the original building, it uses 3.6\% less heat than EnergyPlus, and the hourly heat load of the two models differs by 2.2~kW on average, 4.1\% of the mean in EnergyPlus. In the renovated building, both models use 5.7~MWh, and the hourly heat load differs by 0.8~kW on average, 5.0\% of the mean.

\subsection{Heating System}\label{sec:HeatingSystem}

The building connects to the district heating network through a substation, which heats a secondary water loop that feeds one radiator per zone. We model the loop and the radiators as thermal nodes with their own heat capacity, coupled to the zones of Section \ref{sec:ThermalModel} through the radiator output $\Phi_{radiator}$. The substation controls the supply temperature $\theta_{supply}$ of the loop along a weather-compensated heating curve, the standard control of district heating substations \cite{wien_energie_tabfw_2025}. The supply setpoint rises linearly from $\theta_{supply}^{min}$ at the heating threshold $\theta_e^{max}$ to $\theta_{supply}^{max}$ at the design outdoor temperature $\theta_e^{min}$:

\begin{flalign}
&\theta_{supply}^{set} = \theta_{supply}^{min} + \left( \theta_{supply}^{max} - \theta_{supply}^{min} \right) \min\left\{ 1, \max\left\{ 0, \frac{\theta_e^{max} - \theta_e}{\theta_e^{max} - \theta_e^{min}} \right\} \right\} && \label{eq:heating_curve}
\end{flalign}

The substation tracks this setpoint with a proportional controller that reaches its capacity $\Phi_{substation}^{max}$ when the supply temperature is $\Delta\theta_{substation}$ below the setpoint, and the supply temperature follows from the balance between the heat the substation delivers and the heat the radiators take:

\begin{flalign}
&\Phi_{substation} = \Phi_{substation}^{max} \min\left\{ 1, \max\left\{ 0, \frac{\theta_{supply}^{set} - \theta_{supply}}{\Delta\theta_{substation}} \right\} \right\} && \label{eq:substation} \\
&C_{loop} \frac{d\theta_{supply}}{dt} = \Phi_{substation} - \sum_{z \in \mathcal{Z}} \Phi_{water,z} && \label{eq:loop}
\end{flalign}

where $C_{loop}$ is the heat capacity of the water in the pipes and the heat exchanger, $\Phi_{water,z}$ is the heat the water brings into the radiator of zone $z$, and $\mathcal{Z}$ is the set of all zones in the building. The substation heat $\Phi_{substation}$ is the heat the building takes from the district heating network, and Section \ref{sec:Metrics} evaluates all costs and flexibility on it. The heating curve is also the lever of the operator, since capping $\theta_{supply}^{set}$ limits the heat that reaches every apartment (Section \ref{sec:Measures}).

The heat $\Phi_{water}$ that a radiator receives from the loop depends on the opening $u$ of its valve, and its output $\Phi_{radiator}$ on its temperature difference to the room (\ref{app:params}). A thermostatic radiator valve sets the opening in proportion to the gap between its setpoint $\theta_{valve}^{set}$ and the operative temperature of the zone:

\begin{flalign}
&u = \min\left\{ 1, \max\left\{ 0, \frac{\theta_{valve}^{set} - \theta_{op}}{\Delta\theta_{valve}} \right\} \right\} && \label{eq:valve}
\end{flalign}

where $\Delta\theta_{valve}$ is the proportional band. A proportional valve settles the room below its setpoint, at the temperature where the valve opening matches the heat demand of the room, so we calibrate the setpoints to reach the target room temperatures of the case study (Section \ref{sec:CaseHouseholds}).

We size each radiator for the heat loss of its zone at the design outdoor temperature $\theta_e^{min}$, and the substation for the heat loss of the building (\ref{app:params}). The DR measures of Section \ref{sec:Measures} act on this system through the supply setpoint and the valves.

\subsection{Daily Routines of the Residents}\label{sec:Behavior}

We model the residents of each apartment with time-use diaries, which set the internal gains of its two zones and the times its rooms are in use. In a time-use survey, each household member aged 10 or older records their main activity and location over one weekday and one weekend day in 10-min slots. We merge the diaries of all members of a household for the same day and map them to the 15-min control step, taking for each step the 10-min slot that covers most of it. In each step, every member is away, at home and awake, or at home and asleep, with sleep and illness in bed counted as asleep. Children under 10 keep no diary and add no internal gains.

We group the households into six types by their size, the labor status of their members and the presence of children. For a given mix of household types, we round the shares to whole apartments with the largest remainder method and assign the types to the apartments at random. We then place one household of the assigned type in every apartment, selected with probability proportional to its survey weight. The household repeats its weekday diary on every weekday and its weekend diary on weekends and public holidays. The diaries set the internal gains $\Phi_{internal}$ of the two zones of each apartment. Members at home and awake heat the day zone, and members asleep heat the night zone. Appliances such as the refrigerator add a constant heat output, and cooking, lighting and electronics add heat while a member is at home and awake. We scale the heat from these activities so that the internal gains, averaged over time and over the household mix, match the standard value $q_{internal}$ per floor area of the TABULA calculation method \cite{loga_tabula_method_2013} (\ref{app:params}). The diaries thus change when and where the internal heat is released and how it differs between households, while its expected average stays at $q_{internal}$.

The diaries also define when each room is in use. The living room is in use while at least one member is at home and awake, and the bedroom while at least one member is asleep. Occupants keep the two rooms at different target temperatures and set each valve once, so the valve setpoints $\theta_{valve}^{set}$ stay fixed outside the DR measures. Section \ref{sec:Metrics} evaluates thermal comfort only in rooms in use, against the target of each room.

To isolate the effect of the occupants, we compare every scenario with a reference with constant occupancy. The reference follows the standard engineering assumption, in which every zone receives the constant gain $q_{internal} A_f$ and the smart heads treat every room as in use.

\subsection{Demand Response Events}\label{sec:PriceEvents}

We focus on the hours in which heat is most expensive for the operator, which we call DR events. The operator identifies the events from the heat generation cost of the next day against a fixed price threshold $\lambda^{thr}$ and announces them a day ahead. A step belongs to an event if its price reaches the threshold:

\begin{flalign}
&e_t = \mathbf{1}\left[ \lambda_t \geq \lambda^{thr} - \Delta\lambda^{tol} \right] && \label{eq:event_rule}
\end{flalign}

where $\lambda_t$ is the heat generation cost in step $t$, the marginal cost of the heat that the operator supplies (Section \ref{sec:CaseInputs}), $\mathbf{1}[\cdot]$ equals one if its condition is true and zero otherwise, and $\Delta\lambda^{tol}$ is a small tolerance. We set $\lambda^{thr}$ to the $(1 - s_{event})$ quantile of the heat generation cost over the study period, so that the events cover the most expensive share $s_{event}$ of its steps. With the tolerance, all hours at the same heat generation cost count alike. Finally, we merge events separated by less than $D^{gap}$ and drop events shorter than $D^{min}$, which gives the event steps with $e_t = 1$. An event therefore lasts as long as the price stays high, at any time of day, from a short price peak to a whole day on which the gas peak boilers run.

\subsection{Demand Response Measures}\label{sec:Measures}

The baseline M0 operates the building without DR, with the heating curve setting the supply temperature and the thermostatic valves keeping their fixed setpoints. Measures M1 to M3 are the options available to the operator, ordered by the level of control they require (Table \ref{tab:measures}). The simplest, M1, caps the supply temperature at the substation and needs no investment in the apartments. For M2 and M3, the operator installs smart valve heads on every radiator, which reduce the heating during the DR events (M2) or also plan the heating of each apartment around them with a linear program (M3).

\begin{table}[H]
\centering
\small
\caption{Demand Response Measures}
\label{tab:measures}
\begin{tabular}{@{}l*{4}{c}@{}}
\toprule
 & M0 & M1 & M2 & M3 \\
 & Baseline & Cap & Shed & Shift \\
\midrule
\textit{Equipment} & & & & \\
\quad Thermostatic valves & \checkmark & \checkmark & \checkmark & \checkmark \\
\quad Smart valve heads & $\times$ & $\times$ & \checkmark & \checkmark \\
\quad Planner per apartment & $\times$ & $\times$ & $\times$ & \checkmark \\
\midrule
\textit{Acts on} & & & & \\
\quad Supply temperature & $\times$ & \checkmark & $\times$ & $\times$ \\
\quad Valve setpoints & $\times$ & $\times$ & \checkmark & \checkmark \\
\midrule
\textit{Active} & & & & \\
\quad Before DR events & $\times$ & $\times$ & $\times$ & \checkmark \\
\quad During DR events & $\times$ & \checkmark & \checkmark & \checkmark \\
\quad After DR events & $\times$ & $\times$ & $\times$ & \checkmark \\
\bottomrule
\end{tabular}
\end{table}

\subsubsection{Cap (M1)}\label{sec:Capping}

The operator caps the supply setpoint of Eq. \eqref{eq:heating_curve} at $\theta_{supply}^{cap}$ during events. This limits the heat every radiator can deliver and works with the existing thermostatic valves. Since the cap acts on all apartments of the building at once, its value alone decides how cold the coldest apartment becomes. The operator sets the heating curve for each substation and can therefore choose the cap for each building. We set $\theta_{supply}^{cap}$ for each envelope to the lowest value, in steps of 5~K, that keeps every living room at or above the lowest room temperature allowed during events, $\theta_{event}^{min}$, the same floor that M2 and M3 apply. We determine this value with a sweep over the cap in the scenario with constant occupancy and accept a shortfall of up to 0.1~K (\ref{app:measures}). A better envelope lowers the heat loss that the radiators must cover, so the rooms stay warm at a lower supply temperature and the cap can be lower.

\subsubsection{Shed (M2)}\label{sec:Shedding}

For M2, the operator installs smart valve heads on all radiators and transmits the event indicator $e_t$ to them with the day-ahead announcement of Section \ref{sec:PriceEvents}. During events, the head replaces the setpoint and the band of Eq. \eqref{eq:valve}:

\begin{flalign}
&\theta_{valve,t}^{set} = \theta_{event}^{min} + \Delta\theta_{smart} && \forall t : e_t = 1 && \label{eq:shed_setpoint} \\
&\Delta\theta_{valve,t} = \Delta\theta_{smart} && \forall t : e_t = 1 && \label{eq:shed_band}
\end{flalign}

where $\theta_{event}^{min}$ is the lowest room temperature allowed during an event and $\Delta\theta_{smart}$ is the proportional band of the smart head. During an event, the valve therefore stays closed until the room cools to $\theta_{event}^{min} + \Delta\theta_{smart}$, and then opens gradually until it is fully open at $\theta_{event}^{min}$. Outside events, the head acts as the thermostatic valve of M0. The value of $\theta_{event}^{min}$ differs between room types (\ref{app:measures}).

With time-use occupancy, the heads also know the typical week of the household, given by its weekday and weekend diaries. Smart heads typically run such weekly schedules, and occupants can override them at any time, so the operator needs no live data on who is at home. During events, the heads let a room that the typical week expects to be unused cool to $\theta_{unused}^{min}$ instead of $\theta_{event}^{min}$, and raise its setpoint back to $\theta_{event}^{min} + \Delta\theta_{smart}$ at the step the room comes into use. Outside events, the setpoints stay those of M0. In our simulation, the households follow their typical week and do not override the heads.

\subsubsection{Shift (M3)}\label{sec:Shifting}

In M3, the smart heads of each apartment also plan its heating around every event, with the day-ahead heat generation cost that the operator transmits together with $e_t$. The planning window $\mathcal{T}_\varepsilon^{plan}$ of event $\varepsilon$ runs from $D_{plan}^{pre}$ before the event to $D_{plan}^{post}$ after it and starts no earlier than the end of the previous event. At its start, the heads of apartment $a$ solve one linear program for the heat $\Phi_{zone,z,t}$ that the radiators deliver to its zones $z \in \mathcal{Z}_a$, so as to minimize the heat cost of the operator, following the economic MPC formulation for buildings \cite{oldewurtel_mpc_2012, drgona_mpc_2020}:

\begin{flalign}
&\min_{\Phi_{zone}} \quad \sum_{t \in \mathcal{T}_\varepsilon^{plan}} \sum_{z \in \mathcal{Z}_a} \left( \lambda_t\, \Delta t\, \Phi_{zone,z,t} + c_{ramp} \left| \Phi_{zone,z,t} - \Phi_{zone,z,t-1} \right| \right) && \label{eq:plan_objective}
\end{flalign}

\noindent subject to:

\begin{flalign}
&x_{a,t+1} = \mathbf{A}_a\, x_{a,t} + \mathbf{B}_a\, \Phi_{zone,a,t} + \mathbf{E}_a\, w_{a,t} && \forall t && \label{eq:plan_dynamics} \\
&\theta_{op,a,t} = \mathbf{C}_a\, x_{a,t} + \mathbf{D}_a\, w_{a,t} && \forall t && \label{eq:plan_output} \\
&\theta_{room,z,t}^{min} + \Delta\theta_{guard} \leq \theta_{op,z,t} \leq \theta_{preheat} && \forall z, t && \label{eq:plan_comfort} \\
&0 \leq \Phi_{zone,z,t} \leq \Phi_{zone,z,t}^{max} && \forall z, t && \label{eq:plan_heat}
\end{flalign}

where $\Delta t$ is the 15-min step, $c_{ramp}$ is a small penalty on changes in the planned heat, $x_{a,t}$ collects the mass and air temperatures of the two zones of the apartment, $\Phi_{zone,a,t}$ collects their planned heat, $w_{a,t}$ collects the outdoor and ground temperatures, the forecast gains and the mass temperatures of the neighboring zones, $\theta_{op,a,t}$ collects the operative temperatures, and $\Phi_{zone,z,t}^{max}$ is the maximum heat output of the radiators. The matrices $\mathbf{A}_a$ to $\mathbf{E}_a$ follow from Eqs. \eqref{eq:mass_node}--\eqref{eq:surface_node} for the zones of the apartment. Eq. \eqref{eq:plan_comfort} keeps every room a margin $\Delta\theta_{guard}$ above its lower limit $\theta_{room,z,t}^{min}$, which falls to $\theta_{event}^{min}$ during events, and below the pre-heating limit $\theta_{preheat}$.

Outside events, the heads follow the plan within the window. During events, they follow Eqs. \eqref{eq:shed_setpoint} and \eqref{eq:shed_band} of M2. Outside the planning windows, they act as the thermostatic valves of M0. With time-use occupancy, the lower limit during events follows the typical week as in M2. \ref{app:measures} describes how the plan values the stored heat, lets the rooms recover after an event and sets the valves.

\subsection{Sharing the Cost Reduction}\label{sec:Sharing}

A measure lowers the cost of the heat that the operator supplies, and the way the operator bills its customers decides how much of this reduction reaches the residents and which apartments receive it. We compare four sharing schemes, two tariffs and two rebates (\ref{app:metrics}). Under the current flat tariff, the residents pay a fixed energy price for the heat they use, so they save only through the heat a measure avoids, while the gain from moving heat out of expensive hours stays with the operator. Under a dynamic tariff, the residents pay the heat generation cost for their heat and a fixed charge for the other costs of supply, the marginal-cost pricing of district heating \cite{lygnerud_price_models_2024, difs_marginal_cost_2009}, and thus receive the full cost reduction of the operator. Both tariffs split the bill of the building among the apartments by metered consumption and floor area, so the share of an apartment follows its heat use.

The rebates separate the size of the gain from its distribution. The bills stay as in M0, and the operator pays its full cost reduction to the residents, in equal shares (equal rebate) or in proportion to the comfort loss of each apartment (comfort rebate). This is the same total as at the dynamic tariff, so the two rebates only change how it is split. When we compare household types, we also share the smaller cost reduction at the flat tariff through the same two rebates. Rebates for reduced consumption in peak periods are an established form of DR in electricity \cite{faruqui_household_2010}, and Lygnerud and Yang \cite{lygnerud_price_models_2024} argue that district heating customers who provide flexibility should be compensated from the gains. The equal rebate rewards participation alone, while the comfort rebate compensates the residents who give up the most comfort.

\subsection{Evaluation Metrics}\label{sec:Metrics}

We evaluate the measures against the baseline M0 under the same weather, heat generation cost and households, at the level of the building and of its apartments (\ref{app:metrics}). For flexibility, we report the load reduction during events. For costs, we compare the cost reduction of the operator with that of the residents under the four sharing schemes. For comfort, the comfort loss counts the degree-hours by which the rooms in use fall below their targets, against M0. Comfort violations count the 15-min steps in which a room in use is below $\theta_{event}^{min}$, the lowest temperature to which the measures may cool it during events.

\section{Case Study}\label{sec:CaseStudy}

\subsection{Building and Heating System}\label{sec:CaseBuilding}

We apply the framework to a municipal housing building in Vienna. Apart from the supply temperature cap (M1), the measures that we study require investments and interventions inside the apartments. These investments are easier to scale when one owner can decide for many buildings. The City of Vienna is the largest municipal housing manager in Europe \cite{wiener_wohnen_about}. It owns about 1,800 residential complexes with 221,213 apartments \cite{wiener_wohnen_gb_2024} (24\% of all households in the city \cite{statistik_austria_wohnen_2020}). By 2040, the City plans to convert the heat supply of all these complexes to low-carbon sources \cite{wiener_wohnen_gb_2024}.

In Austria, district heating supplies 65.0\% of municipal apartments, compared with 27.9\% of all primary residences \cite{statistik_austria_wohnen_2020}, which places a large share of this stock on the networks of district heating operators. We focus on the buildings that the City built between the two world wars \cite{pajtak_2021}, which combine solid brick walls with cast-iron radiators designed for high supply temperatures, giving them high heat losses and a large thermal mass. We describe such a building with the TABULA typology, which defines reference buildings with typical envelope properties for the residential stocks of 20 European countries by building type and construction period \cite{loga_tabula_2016}. We use its archetype for Austrian apartment blocks constructed between 1919 and 1944 (AT.N.AB.02).

\begin{figure}[H]
\centering
\includegraphics[width=0.6\textwidth]{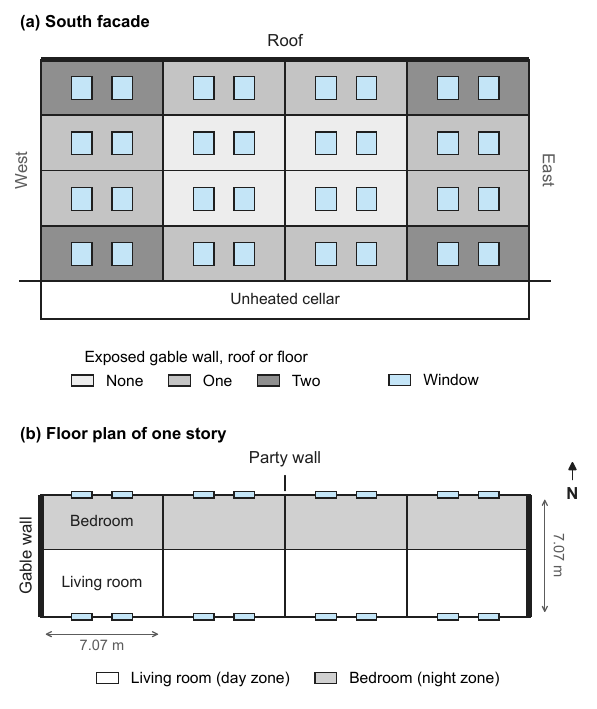}
\caption{Case study building with 16 apartments on four stories. (a) South facade, with apartments shaded by the number of exterior surfaces besides their two facades. (b) Floor plan of one story, the same on all four stories, with the living room (day zone) on the south facade and the bedroom (night zone) on the north facade.}
\label{fig:building}
\end{figure}

The model building comprises 16 apartments on four stories with four apartments each, giving a heated floor area of 800~m$^2$ (Figure \ref{fig:building}). The apartments have a floor area of 50~m$^2$ and a story height of 3.2~m, reflecting the high ceilings of these buildings, and extend through the full depth of the building. The living room (day zone) faces south and covers 55\% of the floor area, and the bedroom (night zone) faces north. Windows cover 14\% of each long facade. Neighboring apartments share party walls, so only the first and last apartment of each story have an exterior side wall. The ground floor sits above an unheated cellar and the top floor below the roof.

We simulate the building with two envelopes (Table \ref{tab:envelope}). The original envelope takes the U-values of the TABULA archetype \cite{loga_tabula_2016}, ranging from 0.71~W/m$^2$K for the floor above the cellar to 2.20~W/m$^2$K for the windows. The renovated envelope represents the same building after a thermal renovation of all four envelope components to the maximum U-values that the Austrian building code guideline OIB-RL~6 sets for new buildings \cite{oib_rl6_2019}, which lowers the external wall U-value from 1.90 to 0.35~W/m$^2$K. The new windows also lower the solar transmittance of the glazing and the air change rate (\ref{app:params}). The renovation changes the envelope only and keeps the brick walls, the radiators and the substation of the original building. We also keep the room targets and thus neglect the behavioral rebound effect, in which residents heat more once a renovation lowers their heating cost \cite{haas_rebound_2000}.

\begin{table}[H]
\centering
\caption{U-Values of the Original and Renovated Envelopes}
\label{tab:envelope}
\begin{tabular}{lcc}
\toprule
U-value (W/m$^2$K) & Original & Renovated \\
\midrule
External wall & 1.90 & 0.35 \\
Windows & 2.20 & 1.40 \\
Roof & 0.80 & 0.20 \\
Floor above cellar & 0.71 & 0.40 \\
\bottomrule
\end{tabular}
\end{table}

The building connects to the district heating network of Vienna through a substation on the secondary network. The secondary networks in Vienna run supply temperatures between 63 and 90~$^\circ$C \cite{egenius_fernwaerme_wien}, which set the two ends of the heating curve, and Wien Energie, the district heating supplier of Vienna, specifies a design outdoor temperature of $-12$~$^\circ$C \cite{wien_energie_tabfw_2025}. Wien Energie sets the contracted connection power of a building from its calculated heat load and enforces it with a flow limiter \cite{wien_energie_tabfw_2025}. We therefore set the substation capacity of Eq. \eqref{eq:substation_size} to the design heat load of the original building, 86.5~kW. The zones have one cast-iron radiator each, sized for the design heat loss of the zone with a margin of 15\% \cite{oenorm_h7500_1_2015}. \ref{app:params} gives the parameters of the thermal model and the heating system.

\subsection{Heat Generation Cost}\label{sec:CaseInputs}

The study period covers the two weeks from 5 to 18 January 2026, with a mean outdoor temperature of $-2.7$~$^\circ$C. We take the outdoor temperature and the direct and diffuse irradiance for Vienna at 15-min resolution from Open-Meteo \cite{zippenfenig_openmeteo_2024}, based on the ERA5 reanalysis \cite{hersbach_era5_2020}.

We derive the heat generation cost from the district heating supply dispatch model of the Hotmaps toolbox \cite{hartner_hotmaps_dispatch_2019}, which finds the lowest-cost operation of the heat generators of Vienna. We run it with the plants of the network in the winter 2025/26 and a heat demand that follows the outdoor temperature of the study period (\ref{app:price}). The heat generation cost is the dual of its demand balance, the marginal cost of the last unit of heat. On the cold days from 5 to 12 January, the gas peak boilers set the price at 55.3~EUR/MWh for most of each day. On the other days, the price mostly stays near 20~EUR/MWh, the cost of industrial waste heat.

\begin{figure}[H]
\centering
\includegraphics[width=\textwidth]{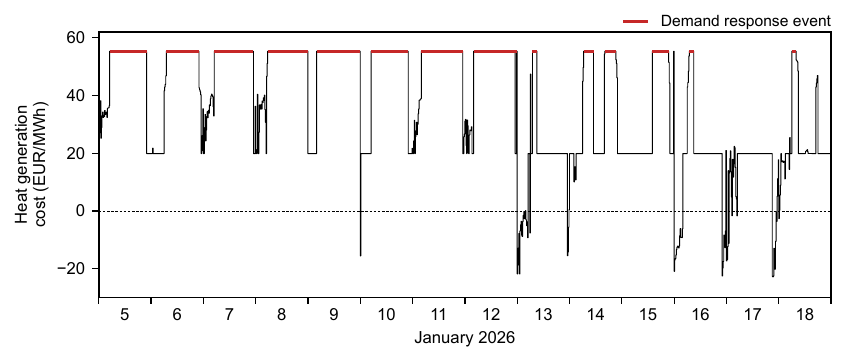}
\caption{Heat generation cost over the study period from 5 to 18 January 2026, with the 14 demand response events in red.}
\label{fig:price_events}
\end{figure}

We set the threshold of Eq. \eqref{eq:event_rule} at the most expensive 20\% of the steps (\ref{app:measures}), which places it at the cost of the gas peak boilers. These boilers set the price for about half of the study period, and all of these hours enter the events because they cost the same. The rule therefore selects 14 events with 167.5~h in total, with durations between 2 and 20~h. On the cold days, the events run from about 04:00 to midnight. The heat generation cost averages 55.2~EUR/MWh during the events and 19.6~EUR/MWh outside them. Figure \ref{fig:price_events} shows the heat generation cost and the DR events over the study period.

\subsection{Households}\label{sec:CaseHouseholds}

We populate the 16 apartments with the time-use diaries of 990 Austrian households from the last heating season of the Austrian Time Use Survey, October 2022 to January 2023 \cite{statistik_austria_zve_2023}. Since the survey does not record whether a household lives in municipal housing, we take the shares of the six household types from the households in municipal housing in the 2020 EU Statistics on Income and Living Conditions (EU-SILC) \cite{statistik_austria_wohnen_2020} (Table \ref{tab:household_mix}).

\begin{table}[H]
\centering
\small
\caption{Household Types of the Case Study. ``Family'' households have at least one member under 18. ``Other'' households have no employed member and at least one member who is not retired.}
\label{tab:household_mix}
\begin{tabular}{@{}lrrr@{}}
\toprule
Household type & Share (\%) & Apartments & Diaries \\
\midrule
Retired single & 18 & 3 & 129 \\
Retired couple & 7 & 1 & 92 \\
Working single & 17 & 3 & 230 \\
Working adults & 15 & 2 & 197 \\
Family & 28 & 5 & 255 \\
Other & 15 & 2 & 87 \\
\midrule
Total & 100 & 16 & 990 \\
\bottomrule
\end{tabular}
\end{table}

We assume that occupants keep the living room at 20~$^\circ$C and the bedroom at 18~$^\circ$C, in line with local energy advice and international health guidance. Vienna's environmental advice service recommends 20 to 22~$^\circ$C for living rooms and 16 to 18~$^\circ$C for bedrooms \cite{umweltberatung_raumtemperatur}. We set the bedroom target at the upper end of this range, to the minimum indoor temperature of 18~$^\circ$C that the WHO housing and health guidelines recommend \cite{who_housing_2018}. We calibrate the valve setpoints $\theta_{valve}^{set}$ of each envelope so that the median temperatures of the baseline (M0) over the study period reach these targets (\ref{app:params}).

\subsection{Scenarios}\label{sec:CaseScenarios}

We evaluate the measures in four scenarios, which combine the original and the renovated envelope with time-use and with constant occupancy. All four scenarios use the same room targets. Occupancy changes only the internal gains and the rooms in use. With constant occupancy, every zone receives the constant gain $q_{internal} A_f$ and all rooms count as in use. We simulate M0 to M3 in all four scenarios and compare each measure with M0 of the same scenario. To capture differences in occupancy between households, we run the two scenarios with time-use occupancy with 512 samples of households per building and average the results over the samples. \ref{app:params} describes the warm-up, the sampling and the implementation.

\section{Results}\label{sec:Results}

\subsection{A Close Look at Two Demand Response Events}\label{sec:ResShift}

\begin{figure}[H]
\centering
\includegraphics[height=7.8cm]{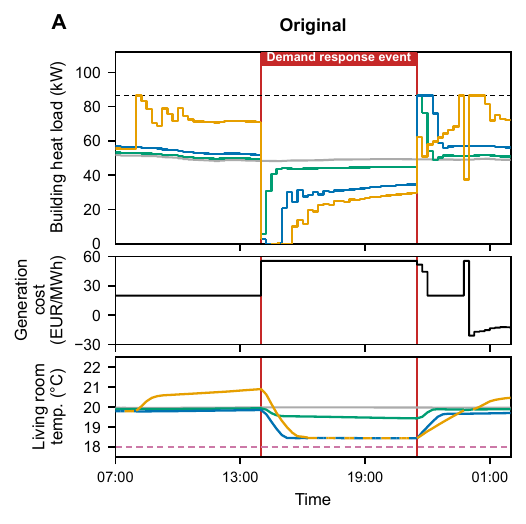}\hspace{0.6em}%
\includegraphics[height=7.8cm]{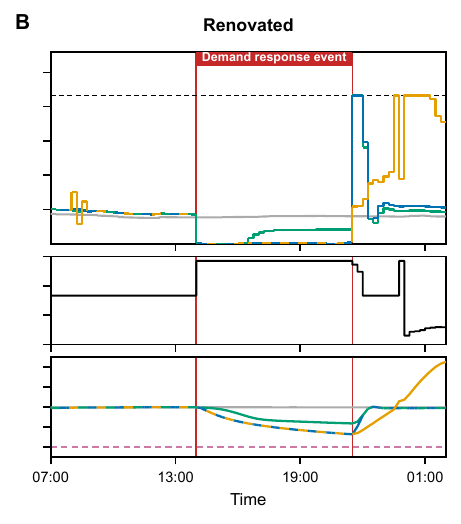}
\par\vspace{0.2em}
\includegraphics[width=0.68\textwidth]{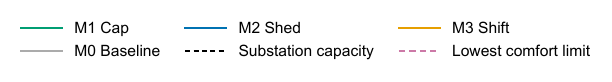}
\caption{Heat load of the building (top), heat generation cost (middle) and mean living-room temperature (bottom) of M0 to M3 around the demand response event of 15 January, 14:00 to 21:30, in (A) the original and (B) the renovated building. Shifting pre-heats before the event in the original building and delays its rebound into the negative prices after midnight in the renovated building.}
\label{fig:event_short}
\end{figure}

To show how the measures work, we first examine two of the 14 events in detail, a short afternoon event and the longest event of the study period. In these examples, we assume constant occupancy, so that all rooms are in use and receive constant internal gains. Figure \ref{fig:event_short} shows the event of 15 January, from 14:00 to 21:30, when the gas peak boilers set the heat generation cost at 55.3~EUR/MWh. In the original building, M0 uses 48.9~kW on average during the event and keeps the living rooms at 20.0~$^\circ$C. M1 reduces the load by 48~kWh (13\%), M2 by 164~kWh (45\%) and M3 by 222~kWh (61\%). Under M1, the living rooms cool by 0.5~K. Under M2 and M3, they cool to 18.4~$^\circ$C by the end of the event, just above the lowest comfort limit of 18~$^\circ$C. M3 reduces the load the most because it pre-heats the apartments before the event. At 08:00, the load reaches the substation capacity of 86.5~kW. It then stays between 68 and 84~kW until the event and raises the living rooms to 20.9~$^\circ$C. After the event, all three measures rebound to the substation capacity. Over the window shown, M2 uses 72~kWh less heat than M0. M3 uses 17~kWh more, as it moves all of the avoided heat into the hours around the event, when the heat generation cost is near 20~EUR/MWh or below.

In the renovated building, M0 uses 15.8~kW during the event (Figure \ref{fig:event_short}B). M1 reduces the load by 80~kWh (68\%). M2 and M3 stop the heating almost entirely and reduce it by 118~kWh (99\%). Under M1, the living rooms cool by 0.8~K. Under M2 and M3, they cool only to 18.6~$^\circ$C by the end of the event, as the renovated envelope loses heat slowly. M3 therefore needs little pre-heating and starts the event with the living rooms at 20.0~$^\circ$C. Instead, it delays the rebound. M1 and M2 rebound to the substation capacity right after the event, when the heat generation cost is still 51.5~EUR/MWh. M3 waits until 23:30 and rebounds into the negative prices after midnight. Over the window shown, M3 uses 91~kWh more heat than M0.

\begin{figure}[H]
\centering
\includegraphics[height=7.8cm]{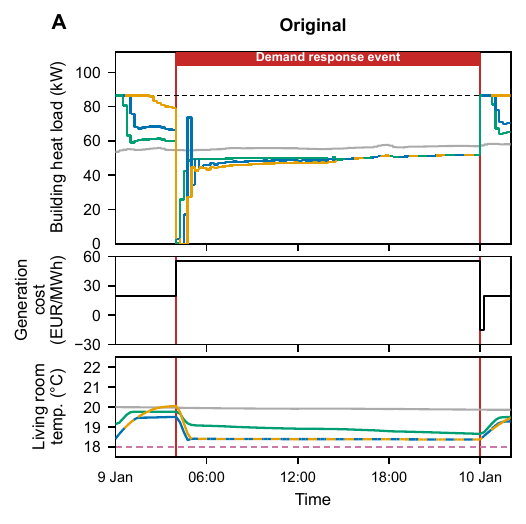}\hspace{0.6em}%
\includegraphics[height=7.8cm]{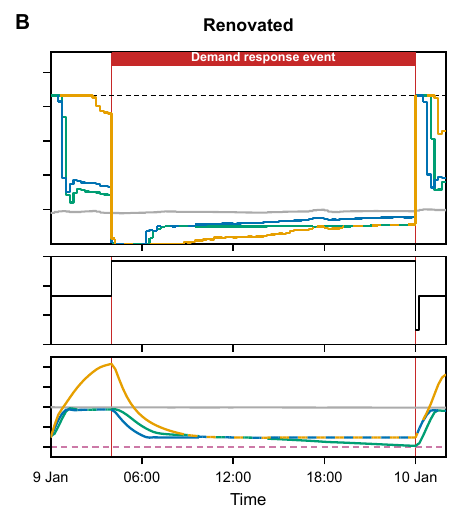}
\par\vspace{0.2em}
\includegraphics[width=0.68\textwidth]{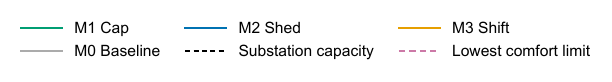}
\caption{Heat load of the building (top), heat generation cost (middle) and mean living-room temperature (bottom) of M0 to M3 around the demand response event of 9 January, 04:00 to midnight, in (A) the original and (B) the renovated building. Over the long event, the load reductions shrink as the living rooms approach the lowest comfort limit.}
\label{fig:event_day}
\end{figure}

The event of 9 January lasts 20~h, from 04:00 to midnight, at a mean outdoor temperature of $-5.3$~$^\circ$C (Figure \ref{fig:event_day}). It starts only 4~h after the event of the previous day. In the original building, the three measures reduce the load by 12 to 17\% during this event. They reduce it most in the first 4~h, by 10.5 to 19.7~kW. In the last 4~h, the reduction falls to 5 to 6~kW, as the living rooms approach the lowest comfort limit and the heating has to keep them there. The short gap after the previous event leaves the building cool, and M2 starts the event with the living rooms at 19.5~$^\circ$C. Within 45~min, 14 of the 16 living rooms cool below 18.5~$^\circ$C, where the smart valve heads start to open. The valves then open almost at the same time and raise the load to 73.7~kW at 04:45.

In the renovated building, the measures reduce the load by 39 to 71\%. M3 pre-heats the living rooms to 22.2~$^\circ$C before the event and uses almost no heat in its first five hours. It achieves the largest reduction, 265~kWh. M1 reduces the load by 197~kWh and M2 by 144~kWh. M2 achieves less because its valve heads start heating at 18.5~$^\circ$C, while the supply temperature cap lets the living rooms cool to 18.1~$^\circ$C.

\subsection{Load Reduction over All Events}\label{sec:ResFlex}

\begin{figure}[H]
\centering
\includegraphics[width=0.9\textwidth]{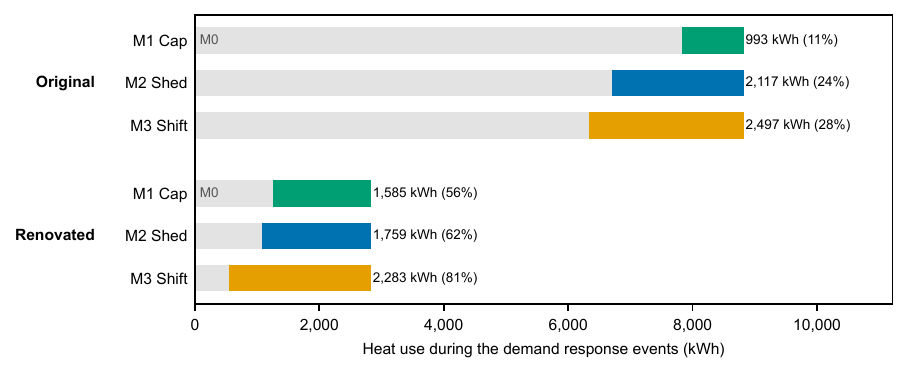}
\caption{Heat use of M0 (grey) and load reduction of M1 to M3 (colored) over the 14 demand response events in the original and the renovated building. Renovation raises the load reduction of the supply temperature cap and lowers that of shedding and shifting.}
\label{fig:event_share}
\end{figure}

Over all 14 events, renovation raises the load reduction of M1 and lowers that of M2 and M3 (Figure \ref{fig:event_share}). M1 gains from its lower supply temperature cap of 30~$^\circ$C. M2 and M3 lose because the renovated building uses less heat during the events, 2,835~kWh against 8,827~kWh in the original building. As a share of this heat, however, the reductions grow from 11 to 28\% in the original building to 56 to 81\% in the renovated building.

\begin{figure}[H]
\centering
\includegraphics[width=0.9\textwidth]{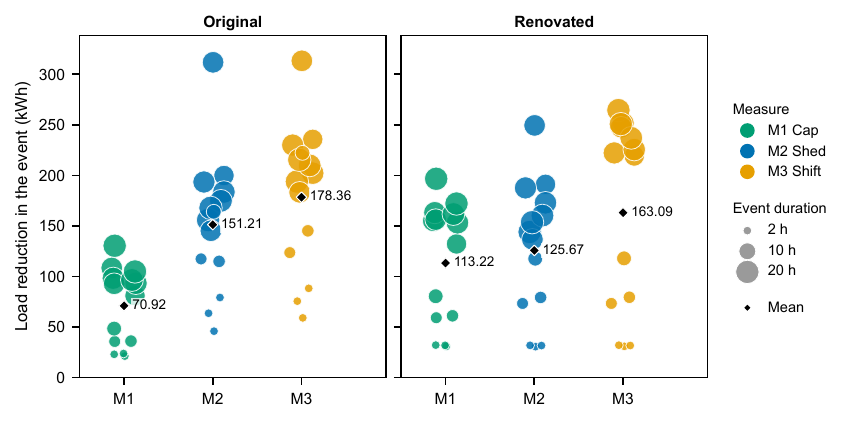}
\caption{Load reduction of M1 to M3 in each of the 14 demand response events, with the dot size giving the event duration and the diamond the mean over the events. Renovation widens the gap between short and long events, most of all for shifting.}
\label{fig:event_flex}
\end{figure}

The reductions also depend on the duration of the event (Figure \ref{fig:event_flex}). In the original building, M3 reduces the load by 59 to 88~kWh in the three events of 2~h and by 183 to 313~kWh in the eight events of 15~h or more. In the renovated building, these ranges are 31 to 32~kWh and 219 to 265~kWh. In the short events, the renovated building uses so little heat that M2 and M3 avoid all of it, and in the 2-h events M1 does too. In the long events, the renovated envelope loses heat slowly, so the heat that M3 stores before the event lasts for hours. Renovation thus reduces the gap between M1 and M3 from 1,504 to 698~kWh.

\subsection{Cost Reduction for the Operator and the Residents}\label{sec:ResSavings}

\begin{figure}[H]
\centering
\includegraphics[width=0.7\textwidth]{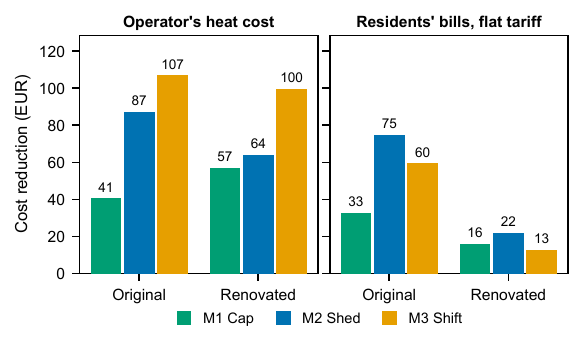}
\caption{Cost reduction of the operator (left) and of all residents together at the flat tariff (right) over the study period. At the flat tariff, the residents receive only part of the cost reduction of the operator, and the least under shifting in the renovated building.}
\label{fig:savings}
\end{figure}

The measures also reduce the cost of the heat that the operator supplies (Figure \ref{fig:savings}). Over the study period, the heat for M0 costs the operator 655~EUR in the original building and 211~EUR in the renovated building. In the original building, M1 reduces this cost by 41~EUR, M2 by 87~EUR and M3 by 107~EUR. In the renovated building, M1 reduces it by 57~EUR, M2 by 64~EUR and M3 by 100~EUR. M3 achieves the largest cost reduction, 16\% in the original and 47\% in the renovated building, as it moves heat from the events into cheaper hours. At the flat tariff, which includes a one-off discount of 37\% on the energy price (\ref{app:metrics}), the residents save less. In the original building, all 16 apartments together save 33~EUR under M1, 75~EUR under M2 and 60~EUR under M3. In the renovated building, they save 16, 22 and 13~EUR. Under M2, this is about 4\% of what the residents pay for heat over the two weeks. The rest of the cost reduction stays with the operator, from 8~EUR under M1 in the original building to 87~EUR under M3 in the renovated building. M3 therefore benefits the operator the most and, in the renovated building, the residents the least.

\begin{figure}[H]
\centering
\begin{minipage}{0.49\textwidth}\centering
\includegraphics[width=\textwidth]{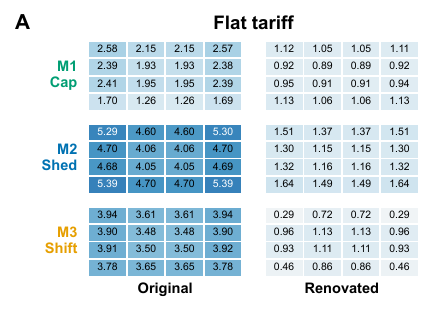}
\end{minipage}\hfill
\begin{minipage}{0.49\textwidth}\centering
\includegraphics[width=\textwidth]{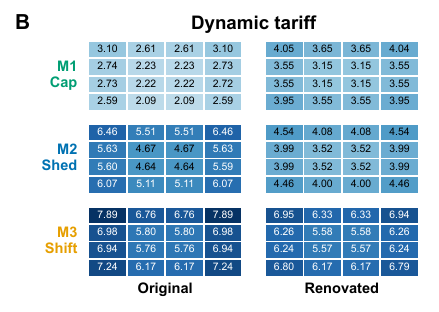}
\end{minipage}
\par\vspace{0.4em}
\begin{minipage}{0.49\textwidth}\centering
\includegraphics[width=\textwidth]{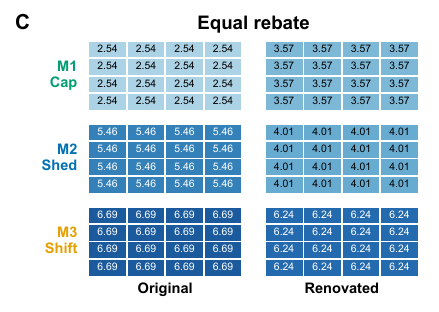}
\end{minipage}\hfill
\begin{minipage}{0.49\textwidth}\centering
\includegraphics[width=\textwidth]{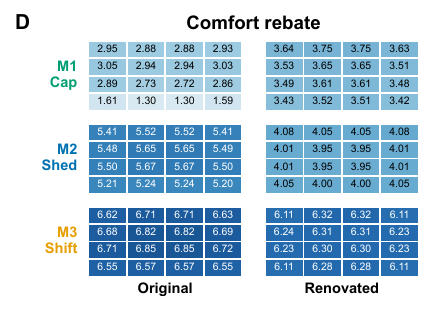}
\end{minipage}
\par\vspace{-0.3em}
\includegraphics{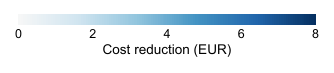}
\caption{Cost reduction per apartment over the study period at (A) the flat tariff and (B) the dynamic tariff, and with (C) the equal rebate and (D) the comfort rebate, shown on the south facade of Figure \ref{fig:building}. At the dynamic tariff, the apartments at the ends of the building receive the most.}
\label{fig:bills_map}
\end{figure}

Figure \ref{fig:bills_map} shows how this cost reduction reaches the apartments under the four sharing schemes. At the dynamic tariff, the bills follow the heat use of the apartments. The apartments at the ends of the building, with an exterior side wall, use the most heat and receive the largest cost reduction, up to 7.89~EUR under M3. The equal rebate pays the same amount to all apartments, from 2.54 to 6.69~EUR depending on the measure and the building. The comfort rebate pays in proportion to the comfort loss. With constant occupancy, the comfort loss under M2 and M3 differs by less than 10\% between apartments, so the comfort rebate stays close to the equal rebate. Under M1 in the original building, however, the apartments on the ground floor lose 122 to 151~K$\cdot$h, about half as much as the apartments above them (256 to 286~K$\cdot$h), and receive a smaller comfort rebate, 1.30 to 1.61~EUR against 2.72 to 3.05~EUR. After renovation, this difference disappears. The two rebates also differ with time-use occupancy (Section \ref{sec:ResSharing}).

\subsection{Daily Routines and Comfort Loss}\label{sec:ResComfort}

With time-use occupancy, the smart valve heads let rooms that are not in use cool to 16~$^\circ$C during the events (Table \ref{tab:behavior}). This raises the load reduction of M2 by 18\% in the original building and by 5\% in the renovated building. M3 gains 6\% in the original building and changes little in the renovated building, where it already avoids 81\% of the heat during the events. M1 uses no information on occupancy, and its reduction stays the same. The cost reduction of the operator changes by about the same shares.

The comfort loss differs between household types (Table \ref{tab:household_comfort}). In the original building, working singles lose 157~K$\cdot$h per apartment under M2. Families and retired couples lose 272 and 274~K$\cdot$h. Households that spend more time at home have more rooms in use during the events and therefore lose more comfort. M3 lowers the comfort loss of all types by 12 to 22\%. M1 causes the smallest comfort loss, from 66~K$\cdot$h for working singles to 114~K$\cdot$h for retired couples. This is about 40\% of the comfort loss under M2.

\begin{table}[H]
\centering
\small
\caption{Effect of Time-Use Occupancy. Change in the load reduction and in the cost reduction of the operator when the measures run with time-use instead of constant occupancy.}
\label{tab:behavior}
\begin{tabular}{lcccc}
\toprule
 & \multicolumn{2}{c}{Load reduction} & \multicolumn{2}{c}{Cost reduction} \\
\cmidrule(lr){2-3}\cmidrule(lr){4-5}
 & Original & Renovated & Original & Renovated \\
\midrule
M1 Cap & 0\% & 0\% & 0\% & 0\% \\
M2 Shed & +18\% & +5\% & +19\% & +5\% \\
M3 Shift & +6\% & $-2$\% & +6\% & $-1$\% \\
\bottomrule
\end{tabular}
\end{table}

In the renovated building, the comfort loss falls to 109 to 205~K$\cdot$h under M2 and to 98 to 187~K$\cdot$h under M3. Under M1, it rises to 91 to 153~K$\cdot$h, as the lower supply temperature cap of 30~$^\circ$C lets the rooms cool further. The comfort loss under M1 then reaches 73 to 84\% of that under M2. Comfort violations are rare, at most 4.3~h per apartment over the study period, and almost absent in the renovated building. M1 causes none in the original building. Under M2, working singles have the most violations, as their rooms cool to 16~$^\circ$C while they are away and need time to warm up after they return. Under M3, retired singles have the most violations, 2.5~h per apartment.

\begin{table}[H]
\centering
\small
\caption{Comfort by Household Type. Comfort violations and comfort loss per apartment over the study period against M0.}
\label{tab:household_comfort}
\begin{tabular}{@{}lrrrrrr@{}}
\toprule
 & \multicolumn{3}{c}{Comfort violations (h)} & \multicolumn{3}{c}{Comfort loss (K$\cdot$h)} \\
\cmidrule(lr){2-4}\cmidrule(lr){5-7}
Household type & M1 Cap & M2 Shed & M3 Shift & M1 Cap & M2 Shed & M3 Shift \\
\midrule
\textit{Original} & & & & & & \\
\quad Working single & 0.0 & 4.3 & 1.8 & 66 & 157 & 123 \\
\quad Retired single & 0.0 & 4.0 & 2.5 & 103 & 237 & 203 \\
\quad Other & 0.0 & 3.5 & 2.0 & 107 & 262 & 226 \\
\quad Working adults & 0.0 & 3.3 & 1.9 & 105 & 256 & 223 \\
\quad Family & 0.0 & 2.9 & 1.8 & 109 & 272 & 240 \\
\quad Retired couple & 0.0 & 2.5 & 1.7 & 114 & 274 & 242 \\
\midrule
\textit{Renovated} & & & & & & \\
\quad Working single & 0.3 & 0.1 & 0.0 & 91 & 109 & 98 \\
\quad Retired single & 0.0 & 0.0 & 0.0 & 142 & 176 & 161 \\
\quad Other & 0.0 & 0.0 & 0.0 & 146 & 193 & 174 \\
\quad Working adults & 0.0 & 0.0 & 0.0 & 143 & 189 & 171 \\
\quad Family & 0.0 & 0.0 & 0.0 & 148 & 202 & 184 \\
\quad Retired couple & 0.0 & 0.0 & 0.0 & 153 & 205 & 187 \\
\bottomrule
\end{tabular}
\end{table}

\subsection{Sharing the Cost Reduction among Households}\label{sec:ResSharing}

\begin{figure}[H]
\centering
\includegraphics[width=\textwidth]{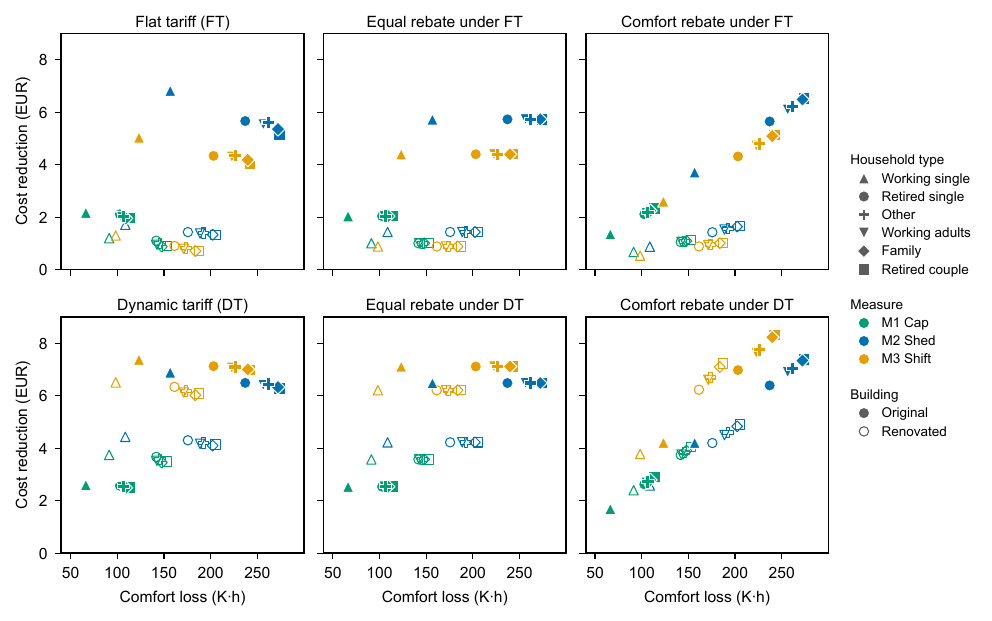}
\caption{Cost reduction against comfort loss per apartment for the six household types under M1 to M3. The top row shows the flat tariff and the two rebates that share its total. The bottom row shows the dynamic tariff and the two rebates that share the full cost reduction of the operator. At the flat tariff, the types that lose the least comfort gain the most. Only the comfort rebate pays more to the types that lose more comfort.}
\label{fig:types}
\end{figure}

The sharing scheme determines which household types receive the most (Table \ref{tab:household_cost}). At the flat tariff, the cost reduction follows the heat that each apartment avoids (Figure \ref{fig:types}, top). Working singles are awake at home during 57 of the 167.5 event hours, against 98 to 122~h for the other types. Their rooms are out of use more often, cool further and avoid more heat. Working singles therefore receive the most, 6.82~EUR under M2 in the original building, and retired couples the least, 5.16~EUR. The households that lose the least comfort thus gain the most. The renovated building shows the same order at lower amounts, and under M1, the differences between the types are small. Shared as an equal rebate, the flat-tariff total of M2 in the original building gives all types 5.73~EUR. Shared as a comfort rebate, it gives retired couples 6.52~EUR and working singles 3.71~EUR.

\begin{table}[H]
\centering
\small
\caption{Cost Reduction by Household Type. Cost reduction per apartment over the study period against M0 (EUR), at the flat (FT) and the dynamic tariff (DT) and with the equal (ER) and the comfort rebate (CR).}
\label{tab:household_cost}
\begin{tabular}{@{}lrrrrrrrrrrrr@{}}
\toprule
 & \multicolumn{4}{c}{M1 Cap} & \multicolumn{4}{c}{M2 Shed} & \multicolumn{4}{c}{M3 Shift} \\
\cmidrule(lr){2-5}\cmidrule(lr){6-9}\cmidrule(lr){10-13}
Household type & FT & DT & ER & CR & FT & DT & ER & CR & FT & DT & ER & CR \\
\midrule
\textit{Original} & & & & & & & & & & & & \\
\quad Working single & 2.17 & 2.60 & 2.53 & 1.69 & 6.82 & 6.89 & 6.48 & 4.20 & 5.04 & 7.37 & 7.11 & 4.21 \\
\quad Retired single & 2.11 & 2.57 & 2.53 & 2.62 & 5.66 & 6.49 & 6.48 & 6.39 & 4.33 & 7.12 & 7.11 & 6.97 \\
\quad Other & 2.03 & 2.53 & 2.53 & 2.71 & 5.61 & 6.44 & 6.48 & 7.04 & 4.34 & 7.09 & 7.11 & 7.75 \\
\quad Working adults & 2.00 & 2.51 & 2.53 & 2.68 & 5.53 & 6.40 & 6.48 & 6.89 & 4.30 & 7.06 & 7.11 & 7.63 \\
\quad Family & 1.95 & 2.49 & 2.53 & 2.78 & 5.35 & 6.32 & 6.48 & 7.33 & 4.18 & 7.00 & 7.11 & 8.23 \\
\quad Retired couple & 1.97 & 2.50 & 2.53 & 2.90 & 5.16 & 6.27 & 6.48 & 7.37 & 4.03 & 6.97 & 7.11 & 8.31 \\
\midrule
\textit{Renovated} & & & & & & & & & & & & \\
\quad Working single & 1.20 & 3.74 & 3.57 & 2.40 & 1.71 & 4.43 & 4.22 & 2.58 & 1.30 & 6.50 & 6.21 & 3.78 \\
\quad Retired single & 1.10 & 3.67 & 3.57 & 3.74 & 1.43 & 4.30 & 4.22 & 4.19 & 0.90 & 6.33 & 6.21 & 6.23 \\
\quad Other & 0.99 & 3.56 & 3.57 & 3.84 & 1.39 & 4.20 & 4.22 & 4.59 & 0.82 & 6.18 & 6.21 & 6.70 \\
\quad Working adults & 0.95 & 3.52 & 3.57 & 3.76 & 1.38 & 4.16 & 4.22 & 4.50 & 0.79 & 6.12 & 6.21 & 6.60 \\
\quad Family & 0.88 & 3.45 & 3.57 & 3.90 & 1.33 & 4.10 & 4.22 & 4.83 & 0.71 & 6.02 & 6.21 & 7.09 \\
\quad Retired couple & 0.90 & 3.50 & 3.57 & 4.04 & 1.32 & 4.14 & 4.22 & 4.90 & 0.72 & 6.08 & 6.21 & 7.23 \\
\bottomrule
\end{tabular}
\end{table}

At the dynamic tariff, the residents receive the full cost reduction of the operator, and the household types receive similar amounts (Figure \ref{fig:types}, bottom). Under M2 in the original building, working singles receive 10\% more than retired couples, against 32\% more at the flat tariff. The measure then has a larger effect than the household type. An apartment receives 2.53~EUR on average under M1, 6.48~EUR under M2 and 7.11~EUR under M3. Only the comfort rebate creates large differences between the types. It reverses the order and pays retired couples 75\% more than working singles, 7.37~EUR against 4.20~EUR.

The sharing scheme also affects which measure gives the residents the largest cost reduction. At the flat tariff, M3 gives all household types less than M2, as it avoids less heat. At the dynamic tariff and with the two rebates that share the same total, M3 pays the residents more than M2, by 10\% on average in the original building and by 47\% in the renovated building. M1 gives the residents the least under all four schemes in the original building. At the dynamic tariff, it is the only measure that pays them more after renovation, 3.57~EUR per apartment on average, as its load reduction is larger there.

\section{Discussion}\label{sec:Discussion}

Our results inform the design of DR programs that a district heating operator can offer to multi-apartment buildings. The operator should choose the measure, the buildings and the sharing scheme carefully, as these choices together determine the size of its cost reduction, the comfort loss of the residents and what they receive in return. 
We observe that shifting gives the operator the largest cost reduction. However, it needs smart valve heads in every apartment. The cheapest smart radiator thermostat in a 2023 consumer test costs 44~EUR \cite{stiftung_warentest_thermostate_2023}. With one radiator per room, this gives 88~EUR per apartment in our building. Over the two weeks alone, shifting reduces the cost of the operator by 6 to 7~EUR per apartment. Recovering the cost of the heads therefore takes a long time. Once installed, however, they can keep the flexibility of the building dispatchable for up to 10 years \cite{bracquene_smart_2020}. The operator could also postpone sharing the cost reduction with the residents until the installation cost is paid off.

The value of the smart heads depends largely on the renovation status of the building. In the original building, shifting avoids far more heat during the events than the supply temperature cap. After renovation, this difference shrinks, and the supply temperature cap alone avoids most of the heat that the building uses during the events. For a renovated stock, the operator could therefore get most of the flexibility without any intervention in the apartments. The residents would still lose comfort, about three quarters as much as under shedding. Future work could test this over the whole stock of an operator, across different building types and through different winters.

The sharing scheme determines how much of the cost reduction reaches each household. At the flat tariff, the residents save only when a measure lowers their heat use. When shifting moves heat to cheaper hours, their bills stay the same and the operator keeps the gain. Among the residents, the households that lose the least comfort receive the largest cost reduction. A dynamic tariff based on the heat generation cost passes the full cost reduction to the residents and reduces the differences between household types. Only the comfort rebate pays the most to the households that lose the most comfort, thereby equalizing the payment per unit of comfort loss across all households. The sharing scheme is thus a choice about fairness as much as about prices.

The choice of sharing scheme also affects which measure pays the residents more. At the flat tariff, shedding pays them more, while shifting saves the operator more. The dynamic tariff and the two rebates align these interests, as the payment to the residents then follows the cost reduction of the operator. The operator could also keep a part of this cost reduction, since any fixed share of it still pays the residents more under shifting. This supports the argument of Lygnerud and Yang \cite{lygnerud_price_models_2024} that district heating customers who provide flexibility should share in its gains.

A DR program is easier to set up when many buildings belong to the same owner. In Vienna, the City owns both the district heating network and a large stock of municipal housing, whose heat supply it plans to convert to low-carbon sources by 2040 \cite{wiener_wohnen_gb_2024}. It could therefore set up a program for many buildings at once and align it with its renovation plans. Renovated buildings could join with the supply temperature cap, and buildings that are not yet renovated could receive smart heads.

The time-use diaries allow us to assess how the measures affect different households. In a real building, the smart heads and the comfort rebate would need occupancy data during operation, in a way that protects the privacy of the residents. A home energy management system could detect the occupancy inside the apartment and send only the comfort loss to the operator. A simpler option is a typical week, which the residents set themselves and can override at any time. The supply temperature cap, the dynamic tariff and the equal rebate need no occupancy data.

We identify five limitations that need to be considered when interpreting our results. First, we simulate a single building over two cold weeks of January 2026, so the results describe one type of building in winter conditions. Second, the smart heads follow the occupancy schedule of each household exactly, and no occupant overrides them. The results with time-use occupancy therefore show the best that heads following a schedule can achieve. Third, the heat generation cost comes from a dispatch model of the heat generators of Vienna that treats the network as a whole, without the capacity limits of its pipes. Flexibility could be worth more at substations where the network is congested. Fourth, our results come from simulations, without measurements in a real building. Fifth, the occupants keep fixed valve setpoints and closed windows. We therefore neglect the behavioral rebound effect, which would raise the heat demand of the renovated building.

\section{Conclusion}\label{sec:Conclusion}

This work examined how a district heating operator can obtain flexibility from a multi-apartment building and share the resulting cost reduction with its residents. We compared a supply temperature cap, shedding and shifting in an original and a renovated building in Vienna, with the occupancy of Austrian households from time-use diaries and four schemes to share the cost reduction.

We find that load shifting reduces an operator's heat cost the most, by 16\% in the original and by 47\% in the renovated building. After renovation, however, a supply temperature cap alone avoids more than half of the heat used during events, without any intervention inside apartments. Households still lose comfort under such a cap, about three quarters as much as under shedding. We also observe that shedding avoids 18\% more heat during events in the original building when occupancy is considered. On a flat tariff, households that lose the least comfort receive the largest cost reduction, and only a comfort rebate corrects this imbalance.

Our findings suggest that operators should match demand response (DR) measures to the renovation status of a building and compensate residents in line with their comfort loss. We conclude that a dynamic tariff combined with a comfort rebate is the fairest way to put this into practice.

Future work could extend this analysis in several directions. A model predictive controller could plan heating for a whole building instead of each apartment. Control that runs at all times, beyond DR events, could reveal further flexibility and show its effect on comfort and costs. A model of the whole district heating system could show how far the flexibility of buildings also reduces other costs of an operator, such as investments in thermal energy storage. A field trial with measured room temperatures and occupancy could test sharing schemes in practice. Finally, studies in countries where district heating is widespread, such as Denmark and Sweden, would show how other tariffs and building stocks change the results.

\newpage
\section*{CRediT Authorship Contribution Statement}

\textbf{Reda El Makroum:} Conceptualization, Data curation, Methodology, Software, Validation, Formal analysis, Investigation, Writing–original draft, Writing–review \& editing, Visualization. \textbf{Lukas Kranzl:} Writing–original draft, Writing–review \& editing, Methodology, Supervision, Funding acquisition.

\section*{Funding}

This work was supported by the European Climate, Infrastructure and Environment Executive Agency (CINEA) through the Horizon Europe projects FLEXGEO [grant number 101147576] and PEDvolution [grant number 101138472].

\section*{Data Availability}

The simulation code, the example case and its input data are openly available under the MIT license at \url{https://github.com/RedaElMakroum/household-heating-flexibility} and archived at \url{https://doi.org/10.5281/zenodo.25629789}. The time-use microdata were provided by Statistics Austria (Time Use Survey 2021/22) and cannot be shared by the authors.

\section*{Declaration of Competing Interest}
The authors declare that they have no known competing financial interests or personal relationships that could have appeared to influence the work reported in this paper.

\section*{Declaration of generative AI and AI-assisted technologies in the manuscript preparation process}
During the preparation of this work the authors used Claude to refine the writing and to support the code for the analysis and figures. After using this tool, the authors reviewed and edited the content as needed and take full responsibility for the content of the published article.

\section*{Acknowledgements}

The authors thank Statistics Austria for providing the scientific use file of the Time Use Survey 2021/22. The authors acknowledge TU Wien Bibliothek for financial support for publishing through its Open Access Funding Programme.

\bibliographystyle{elsarticle-num}
\bibliography{references}

\appendix
\counterwithin*{table}{section}
\section{Nomenclature}\label{app:nomenclature}

\begingroup\small
\setlength{\LTpre}{0pt}\setlength{\LTpost}{0pt}\setlength{\LTleft}{0pt}\setlength{\LTright}{0pt}
\begin{longtable}{@{}p{1.6cm}p{5.2cm}p{1.6cm}p{5.2cm}@{}}
\hline
\endfirsthead
\hline
\endhead
\hline
\endfoot
\hline
\endlastfoot
\multicolumn{4}{@{}l@{}}{\rule{0pt}{2.4ex}\textbf{Sets}}\\[0.2em]
$\mathcal{N}$ & Zones coupled to a zone & $\mathcal{O}$ & Set of facade orientations \\
$\mathcal{T}$ & Time steps of the study period & $\mathcal{T}_\varepsilon^{plan}$ & Planning window of event $\varepsilon$ \\
$\mathcal{Z}$ & Set of zones & $\mathcal{Z}_a$ & Zones of apartment $a$ \\
\multicolumn{4}{@{}l@{}}{\rule{0pt}{3.4ex}\textbf{Indices}}\\[0.2em]
$\varepsilon$ & DR event index & $a$ & Apartment index \\
$j$ & Opaque element index & $k$ & Neighboring zone index \\
$o$ & Facade orientation index & $t$ & Time step index \\
$z$ & Zone index &  &  \\
\multicolumn{4}{@{}l@{}}{\rule{0pt}{3.4ex}\textbf{Parameters}}\\[0.2em]
$\alpha$ & Solar absorptance of opaque surfaces & $\delta_{asleep}$ & One while a member is at home and asleep, else zero \\
$\delta_{awake}$ & One while a member is at home and awake, else zero & $\Delta\theta_{er}$ & Outdoor air to sky temperature difference (K) \\
$\Delta\theta_{guard}$ & Comfort margin of the plans (K) & $\Delta\theta_{plan}$ & Setpoint offset above the plan (K) \\
$\Delta\theta_{rated}$ & Rated mean water to room temperature difference (K) & $\Delta\theta_{smart}$ & Proportional band of a smart valve head (K) \\
$\Delta\theta_{substation}$ & Substation proportional band (K) & $\Delta\theta_{valve}$ & Valve proportional band (K) \\
$\Delta\theta_{water}$ & Water temperature drop at rated output (K) & $\Delta t$ & Time step (h) \\
$\Delta\lambda^{tol}$ & Price tolerance of the event threshold (EUR/MWh) & $\theta_e$ & Outdoor temperature ($^\circ$C) \\
$\theta_e^{max}$ & Heating threshold temperature ($^\circ$C) & $\theta_e^{min}$ & Design outdoor temperature ($^\circ$C) \\
$\theta_{event}^{min}$ & Lowest room temperature during an event ($^\circ$C) & $\theta_g$ & Ground temperature ($^\circ$C) \\
$\theta_i^{design}$ & Design indoor temperature ($^\circ$C) & $\theta_{preheat}$ & Pre-heating limit of the plan ($^\circ$C) \\
$\theta_{room}^{min}$ & Lower comfort limit outside events ($^\circ$C) & $\theta_{room,z,t}^{min}$ & Lower comfort limit of zone $z$ in step $t$ ($^\circ$C) \\
$\theta_{supply}^{cap}$ & Supply temperature cap during events ($^\circ$C) & $\theta_{supply}^{max}$ & Maximum supply temperature ($^\circ$C) \\
$\theta_{target}$ & Target room temperature ($^\circ$C) & $\theta_{unused}^{min}$ & Lowest temperature of unused rooms during an event ($^\circ$C) \\
$\theta_{supply}^{min}$ & Minimum supply temperature ($^\circ$C) & $\lambda_t$ & Heat generation cost (EUR/MWh) \\
$\lambda^{thr}$ & Price threshold of the events (EUR/MWh) & $\pi_{area}$ & Monthly charge per floor area (EUR/(m$^2$ month)) \\
$\pi_{energy}$ & Energy price of the flat tariff (EUR/MWh) & $\rho_g$ & Ground albedo \\
$\Phi_{radiator}^{rated}$ & Rated radiator output (W) & $\Phi_{substation}^{max}$ & Substation capacity (W) \\
$\mathbf{A}_a$--$\mathbf{E}_a$ & Matrices of the linear building model & $A_{building}$ & Heated floor area of the building (m$^2$) \\
$A_f$ & Floor area (m$^2$) & $A_m$ & Effective mass area (m$^2$) \\
$A_{op}$ & Opaque wall area (m$^2$) & $A_{pw}$ & Party wall area (m$^2$) \\
$A_r$ & Roof area (m$^2$) & $A_t$ & Total internal surface area (m$^2$) \\
$A_w$ & Window area (m$^2$) & $c_{iron}$ & Specific heat capacity of cast iron (J/(kg\,K)) \\
$c_{ramp}$ & Penalty on changes in the planned heat (EUR/W) & $c_{water}$ & Volumetric heat capacity of water (J/(m$^3$K)) \\
$C_a$ & Air node heat capacity (J/K) & $C_{fixed}$ & Fixed charge of the dynamic tariff (EUR) \\
$C_{loop}$ & Loop heat capacity (J/K) & $C_m$ & Mass node heat capacity (J/K) \\
$C_{radiator}$ & Radiator heat capacity (J/K) & $\dot{C}_{water}$ & Water heat capacity flow at full valve opening (W/K) \\
$D^{gap}$ & Longest gap merged into an event (h) & $D_{carry}$ & Look-ahead of a plan beyond its window (h) \\
$D^{min}$ & Shortest event duration (h) & $D_{period}$ & Length of the study period (months) \\
$D_{plan}^{post}$ & Planning window after an event (h) & $D_{plan}^{pre}$ & Planning window before an event (h) \\
$D_{recovery}$ & Recovery duration after an event (h) & $e_t$ & Event indicator \\
$f_{radiator}$ & Radiator sizing margin & $F_F$ & Glazed share of window opening \\
$F_{sh}$ & Shading factor & $F_w$ & Non-normal incidence factor \\
$g$ & Total solar energy transmittance of glazing & $h_{as}$ & Air-surface heat transfer coefficient (W/(m$^2$K)) \\
$h_{ms}$ & Mass-surface heat transfer coefficient (W/(m$^2$K)) & $h_r$ & External radiative heat transfer coefficient (W/(m$^2$K)) \\
$h_{sl}$ & Slab coupling per floor area (W/(m$^2$K)) & $H_{as}$ & Air-surface conductance (W/K) \\
$H_{dn}$ & Day-night partition conductance (W/K) & $H_{em}$ & Exterior-mass conductance (W/K) \\
$H_{gm}$ & Ground-mass conductance (W/K) & $H_k$ & Conductance to neighboring zone $k$ (W/K) \\
$H_{ms}$ & Mass-surface conductance (W/K) & $H_{op}$ & Opaque transmission conductance (W/K) \\
$H_{ve}$ & Ventilation conductance (W/K) & $H_w$ & Window conductance (W/K) \\
$I_H$ & Solar irradiance on the horizontal (W/m$^2$) & $I_o$ & Solar irradiance on orientation $o$ (W/m$^2$) \\
$K$ & Radiator constant (W/K$^{n}$) & $m_{iron}$ & Radiator iron mass per rated output (kg/kW) \\
$n$ & Radiator exponent & $n_{ve}$ & Air change rate (h$^{-1}$) \\
$N$ & Number of apartments & $N_{asleep}$ & Members at home and asleep \\
$N_{awake}$ & Members at home and awake & $N_c$ & Number of apartments per story \\
$N_s$ & Number of stories & $P_{active}$ & Heat gain from household activity (W) \\
$P_{asleep}$ & Sensible heat output of a sleeping person (W) & $P_{awake}$ & Sensible heat output of a person awake at rest (W) \\
$P_{base}$ & Constant appliance heat output (W) & $q_{internal}$ & Internal heat gains per floor area (W/m$^2$) \\
$R_{se}$ & External surface resistance (m$^2$K/W) & $s_{event}$ & Share of the most expensive steps that sets the threshold \\
$U$ & Thermal transmittance (W/(m$^2$K)) & $v_{loop}$ & Loop water volume per rated output (L/kW) \\
$v_{radiator}$ & Radiator water volume per rated output (L/kW) & $V$ & Zone air volume (m$^3$) \\
\multicolumn{4}{@{}l@{}}{\rule{0pt}{3.4ex}\textbf{Variables}}\\[0.2em]
$\theta_a$ & Air temperature ($^\circ$C) & $\theta_m$ & Mass temperature ($^\circ$C) \\
$\theta_s$ & Surface temperature ($^\circ$C) & $\theta_{op}$ & Operative temperature ($^\circ$C) \\
$\theta_{op}^{plan}$ & Planned operative temperature ($^\circ$C) & $\theta_{radiator}$ & Radiator mean water temperature ($^\circ$C) \\
$\theta_{supply}$ & Supply temperature ($^\circ$C) & $\theta_{supply}^{set}$ & Supply temperature setpoint ($^\circ$C) \\
$\theta_{valve}^{set}$ & Valve setpoint ($^\circ$C) & $\Phi_m$ & Heat flow to the mass node (W) \\
$\Phi_{internal}$ & Internal heat gains (W) & $\Phi_{radiator}$ & Radiator heat output (W) \\
$\Phi_{sky}$ & Long-wave radiation to the sky (W) & $\Phi_{solar,op}$ & Solar gains through opaque elements (W) \\
$\Phi_{solar,w}$ & Solar gains through windows (W) & $\Phi_{solar}$ & Solar heat gains (W) \\
$\Phi_{st}$ & Heat flow to the surface node (W) & $\Phi_{substation}$ & Substation heat (W) \\
$\Phi_{water}$ & Heat from the water into a radiator (W) & $\Phi_{zone}$ & Planned heat delivered to a zone (W) \\
$\Phi_{zone}^{max}$ & Radiator output at the supply setpoint (W) & $u$ & Valve opening \\
$w_t$ & Vector of outdoor and ground temperatures and gains & $x_t$ & Vector of mass and air temperatures \\
$C_{operator}$ & Heat cost of the operator (EUR) & $C_{residents}$ & Heat bill of the residents (EUR) \\
$L_a$ & Comfort loss of apartment $a$ (K$\cdot$h) & $R_a$ & Rebate to apartment $a$ (EUR) \\
$N_{violation,a}$ & Comfort violations of apartment $a$ (15-min steps) & $\Delta Q_{event}$ & Load reduction during events (kWh) \\
\multicolumn{4}{@{}l@{}}{\rule{0pt}{3.4ex}\textbf{Subscripts and Superscripts}}\\[0.2em]
$a$ & Air & $e$ & Outdoor air \\
$g$ & Ground & $i$ & Interior \\
$m$ & Mass & $max$ & Maximum \\
$min$ & Minimum & $op$ & Opaque \\
$pw$ & Party wall & $r$ & Roof \\
$s$ & Surface & $set$ & Setpoint \\
$w$ & Window &  & \\
\multicolumn{4}{@{}l@{}}{\rule{0pt}{3.4ex}\textbf{Abbreviations}}\\[0.2em]
CV(RMSE) & Coefficient of variation of the root mean square error & DR & Demand response \\
EU-SILC & EU Statistics on Income and Living Conditions & MPC & Model predictive control \\
RC & Resistance-capacitance &  & \\
\end{longtable}
\endgroup

\section{EnergyPlus Verification}\label{app:eplus}

The 16 apartments of the EnergyPlus model, 50~m$^2$ each (7.07 by 7.07~m, 3.2~m high), form four columns on four stories. In every apartment, a day zone takes the front 55\% of the depth with the south window, and a night zone takes the back 45\% with the north window. The surfaces between zones are interzone surfaces, which resolve the layers of the walls and slabs. A plastered brick wall of 30~cm separates the day and night zones of an apartment, with its door closed as in our simulations. The party walls between apartments are brick walls with the U-value $U_{pw}$ of our thermal model, and concrete slabs with fill, screed and a wood floor separate the stories. The exterior walls consist of render, solid brick and plaster, with the brick thickness set so that the wall reaches the original U-value of Table \ref{tab:envelope}. The roof, a fill layer on a concrete slab, and the ground floor, a slab on soil at 10~$^\circ$C, follow the same rule.

For the renovated building, we keep these layers and add insulation with a thermal conductivity of 0.04~W/(m$\cdot$K), 9.3~cm outside the exterior walls, 15~cm on the top ceiling and a thermal resistance below the ground floor, so that they reach the U-values of the renovated envelope (Table \ref{tab:envelope}). The windows and the air change rate also take their renovated values. In both models, the heating capacity of each zone stays that of the original building, as the renovation keeps the radiators.

By default, EnergyPlus derives the exterior convection from the wind and the surface roughness, which gives the walls an external surface resistance of about 0.09~m$^2$K/W. This is more than twice the 0.04~m$^2$K/W that the U-values of ISO 6946 assume \cite{iso_6946_2017}. We therefore fix the exterior convection coefficient at 20.5~W/(m$^2$K), which together with the long-wave exchange of EnergyPlus gives the ISO value.

Both models use the typical-year weather for Vienna \cite{lawrie_tmyx_2022} in two variants, one with the measured solar irradiance and one with all irradiance set to zero. In both variants, we set the sky temperature to the air temperature and fix the wind speed at 4~m/s, so that neither model loses heat to a cold sky. In the case study, our thermal model includes this radiation to the sky (Eq. \eqref{eq:sky}). We also remove precipitation, during which EnergyPlus treats the exterior surfaces as wet and raises their convection. Both models control the operative temperature, which weights the air and mean radiant temperatures by 0.3 and 0.7 as in ISO 13790 \cite{iso_13790_2008}, and use constant internal gains of 3~W/m$^2$.

Table \ref{tab:eplus_tests} extends the heating-season comparison of Table \ref{tab:eplus} by two settings without solar gains, one with operative and one with air temperature control. With operative temperature control, our thermal model of the original building uses 2.2\% less heat than EnergyPlus with solar gains and 3.9\% less without them. With air temperature control and no solar gains, it uses 4.1\% more. Both models rank the apartments alike, with a rank correlation of 0.997 with solar gains. The four interior apartments, which lose heat to the outside only through their front and back facades, use 63\% of the heat of the four corner apartments in our model and 58\% in EnergyPlus. In the renovated building, the differences in heat demand stay between $-1.4$ and $+2.9$\%, and the largest difference for a single apartment falls to 4.1\%. The rank correlation is 0.971 with solar gains, and the interior apartments use 66\% of the heat of the corner apartments in our model and 62\% in EnergyPlus.

\begin{table}[H]
\centering
\small
\caption{Heat Demand of Our Model and EnergyPlus over the Heating Season from October to April by Solar Gains and Temperature Control. The largest apartment difference is the largest difference between the two models in the heat demand of a single apartment.}
\label{tab:eplus_tests}
\setlength{\tabcolsep}{4pt}
\begin{tabular}{@{}lrrrrr@{}}
\toprule
Setting & Our model & EnergyPlus & Difference & Hourly & Largest apartment \\
 & (MWh) & (MWh) & & CV(RMSE) & difference \\
\midrule
\textit{Original} & & & & & \\
\quad Solar gains, operative control & 154.3 & 157.8 & $-2.2$\% & 7.0\% & 5.3\% \\
\quad No solar gains, operative control & 176.1 & 183.2 & $-3.9$\% & 5.2\% & 6.9\% \\
\quad No solar gains, air control & 157.9 & 151.8 & $+4.1$\% & 4.7\% & 5.8\% \\
\midrule
\textit{Renovated} & & & & & \\
\quad Solar gains, operative control & 47.2 & 47.1 & $+0.2$\% & 16.2\% & 4.1\% \\
\quad No solar gains, operative control & 57.7 & 58.5 & $-1.4$\% & 6.2\% & 4.0\% \\
\quad No solar gains, air control & 55.9 & 54.3 & $+2.9$\% & 8.7\% & 3.8\% \\
\bottomrule
\end{tabular}
\end{table}

The cross-check first exposed the envelope link of RC\_BuildingSimulator. With the opaque elements connected directly to the mass node, our thermal model underestimated the heat demand of the original building by 11.4\%, which led us to adopt the ISO formulation of Eq. \eqref{eq:h_em}.

The ISO 13790 mass classes made the brick building cool much faster than in EnergyPlus. We therefore calibrated the two mass parameters, $C_m/A_f$ and $A_m/A_f$, on the outage of the whole original building without solar gains. For pairs of $C_m/A_f$ between 165 and 1,320~kJ/(m$^2$K) and $A_m/A_f$ between 2.5 and 4.4, we compared the mean operative temperature of the building with that of EnergyPlus over the 72~h without heating and the first 24~h after it. A heat capacity of 1,100~kJ/(m$^2$K) with an $A_m/A_f$ of 4.4 gives the lowest root mean square error, 0.26~K. This ratio is at the end of the tested range, as $A_m$ has to stay below the total internal surface area $A_t = 4.5\,A_f$ of ISO 13790. The medium mass class of ISO 13790, 165~kJ/(m$^2$K) with an $A_m/A_f$ of 2.5, gives an error of 9.8~K.

We then calibrated the slab coupling $h_{sl}$ on the outage of one interior apartment on the second story, with all its neighbors heated. For values between 0.8 and 3.0~W/(m$^2$K), the root mean square error of its operative temperature ranges from 0.15 to 0.93~K, with the lowest at 2.0~W/(m$^2$K) and a mean bias of $-0.01$~K. After 72~h without heating, the apartment reaches 11.34~$^\circ$C in our thermal model and 11.48~$^\circ$C in EnergyPlus, as its neighbors supply heat through the party walls and slabs.

Finally, we compared our transposition of the solar irradiance onto the facades and the roof with the irradiance that EnergyPlus computes on the same surfaces. Over the heating season, our irradiance is 4 to 6\% lower on the four facades and 1\% higher on the roof, with hourly correlations of at least 0.98.

\section{Model Equations and Parameters}\label{app:params}

\subsection{Zone Thermal Model}

The conductances follow ISO 13790 from each zone's geometry and envelope. The surface links scale with the effective mass area $A_{m}$ and the total internal surface area $A_{t} = 4.5\,A_{f}$, with $H_{ms} = h_{ms} A_{m}$ and $H_{as} = h_{as} A_{t}$, where the area ratio 4.5 and the heat transfer coefficients $h_{ms} = 9.1$~W/(m$^2$K) and $h_{as} = 3.45$~W/(m$^2$K) are fixed by ISO 13790. The ventilation conductance is $H_{ve} = 1200\,n_{ve}\,V/3600$ in W/K, with 1200~J/(m$^3$K) the volumetric heat capacity of air, $n_{ve}$ the air change rate in h$^{-1}$ and $V$ the zone volume in m$^3$. Our formulation differs from RC\_BuildingSimulator in how the opaque envelope reaches the mass node. RC\_BuildingSimulator connects the opaque elements through their transmission conductance $H_{op}$ directly. ISO 13790 instead treats $H_{op}$ as the series connection of the envelope link and $H_{ms}$, as the Zone5R1C model of the Modelica Buildings library also does \cite{wetter_modelica_2014}:

\begin{flalign}
&H_{op} = \sum_{j} U_j A_{j} && \label{eq:h_op} \\
&\frac{1}{H_{op}} = \frac{1}{H_{em} + H_{gm}} + \frac{1}{H_{ms}} && \label{eq:h_em}
\end{flalign}

where $U_j$ and $A_{j}$ are the thermal transmittance and area of opaque element $j$. Eq. \eqref{eq:h_em} gives the total envelope link $H_{em} + H_{gm}$, which we divide between the outdoor air and the ground in proportion to the shares of $H_{op}$ facing each.

Following ISO 13790, half of the internal gains and all radiator heat enter the air node directly, as in Eq. \eqref{eq:air_node}. The solar gains $\Phi_{solar}$ and the other half of the internal gains split between the mass and the surfaces:

\begin{flalign}
&\Phi_{m} = \frac{A_{m}}{A_{t}} \left( 0.5\,\Phi_{internal} + \Phi_{solar} \right) && \label{eq:phi_m} \\
&\Phi_{st} = \left( 1 - \frac{A_{m}}{A_{t}} - \frac{H_{w}}{h_{ms} A_{t}} \right) \left( 0.5\,\Phi_{internal} + \Phi_{solar} \right) && \label{eq:phi_st}
\end{flalign}

Solar gains reach each zone through its windows and opaque envelope. For each facade orientation $o \in \mathcal{O}$, we transpose the direct and diffuse irradiance onto the facade with the Hay-Davies model \cite{hay_calculation_1980}, adding the irradiance reflected from the ground, $\rho_g I_H / 2$ on a vertical facade with the ground albedo $\rho_g$, and compute the gains following ISO 13790 from three terms:

\begin{flalign}
&\Phi_{solar,w} = \sum_{o \in \mathcal{O}} F_{sh}\, g\, F_F\, F_w\, A_{w,o}\, I_o && \label{eq:solar_w} \\
&\Phi_{solar,op} = \alpha R_{se} \left( \sum_{o \in \mathcal{O}} F_{sh}\, U_{op} A_{op,o}\, I_o + U_r A_{r}\, I_H \right) && \label{eq:solar_op} \\
&\Phi_{sky} = R_{se}\, h_r\, \Delta\theta_{er} \left( \frac{1}{2} \sum_{o \in \mathcal{O}} \left( U_{op} A_{op,o} + U_w A_{w,o} \right) + U_r A_{r} \right) && \label{eq:sky} \\
&\Phi_{solar} = \Phi_{solar,w} + \Phi_{solar,op} - \Phi_{sky} && \label{eq:solar}
\end{flalign}

where $\Phi_{solar,w}$ is the solar gain through the windows, $\Phi_{solar,op}$ is the solar heat absorbed by the opaque walls and roof that conducts inward, and $\Phi_{sky}$ is the long-wave radiation from the envelope to the sky. $I_o$ and $I_H$ are the irradiance on facade orientation $o$ and on the horizontal roof, $A_{w,o}$, $A_{op,o}$ and $A_{r}$ are the window, opaque wall and roof areas of the zone, $U_w$, $U_{op}$ and $U_r$ are their thermal transmittances, $g$ is the total solar energy transmittance of the glazing, $F_F$ is the glazed share of the window opening, $F_{sh}$ is the shading factor, $F_w$ corrects for non-normal incidence, $\alpha$ is the solar absorptance of the opaque surfaces, $R_{se}$ is the external surface resistance, $h_r$ is the external radiative heat transfer coefficient and $\Delta\theta_{er}$ is the mean difference between the outdoor air and sky temperatures. The factor 1/2 in Eq. \eqref{eq:sky} is the view factor of vertical surfaces to the sky, against 1 for the roof.

\subsection{Heating System}

We model a radiator as a single node at its mean water temperature $\theta_{radiator}$, with a heat capacity $C_{radiator}$ that covers both the water and the radiator body:

\begin{flalign}
&C_{radiator} \frac{d\theta_{radiator}}{dt} = \Phi_{water} - \Phi_{radiator} && \label{eq:radiator} \\
&\Phi_{water} = 2\, u\, \dot{C}_{water} \max\left\{ 0, \min\left\{ \theta_{supply} - \theta_{radiator}, \frac{\theta_{supply} - \theta_a}{2} \right\} \right\} && \label{eq:rad_inflow} \\
&\Phi_{radiator} = K \max\left\{ 0, \theta_{radiator} - \theta_a \right\}^{n} && \label{eq:rad_output}
\end{flalign}

where $u \in [0,1]$ is the valve opening, $\dot{C}_{water}$ is the heat capacity flow of the water through a fully open valve, $K$ is the radiator constant and $n$ is the radiator exponent of EN 442 \cite{en_442_2014}. Since $\theta_{radiator}$ is the mean of the supply and return temperatures, the water cools by $2(\theta_{supply} - \theta_{radiator})$ in the radiator, which gives the factor 2. The minimum in Eq. \eqref{eq:rad_inflow} ensures that the water never leaves the radiator colder than the room.

We size each radiator for the heat loss of its zone at the design outdoor temperature $\theta_e^{min}$, and the substation for the heat loss of the building:

\begin{flalign}
&\Phi_{radiator}^{rated} = f_{radiator} \left( H_{em} + H_{gm} + H_w + H_{ve} \right) \left( \theta_i^{design} - \theta_e^{min} \right) && \label{eq:rated_output} \\
&K = \frac{\Phi_{radiator}^{rated}}{\Delta\theta_{rated}^{\,n}} && \label{eq:rad_K} \\
&\dot{C}_{water} = \frac{\Phi_{radiator}^{rated}}{\Delta\theta_{water}} && \label{eq:rad_flow} \\
&C_{radiator} = \Phi_{radiator}^{rated} \left( v_{radiator}\, c_{water} + m_{iron}\, c_{iron} \right) && \label{eq:rad_capacity} \\
&C_{loop} = v_{loop}\, c_{water} \sum_{z \in \mathcal{Z}} \Phi_{radiator,z}^{rated} && \label{eq:loop_capacity} \\
&\Phi_{substation}^{max} = \sum_{z \in \mathcal{Z}} \left( H_{em,z} + H_{gm,z} + H_{w,z} + H_{ve,z} \right) \left( \theta_i^{design} - \theta_e^{min} \right) && \label{eq:substation_size}
\end{flalign}

where $f_{radiator}$ is the sizing margin of the radiators, $\theta_i^{design}$ is the design indoor temperature, $\Delta\theta_{rated}$ is the rated difference between the mean water and room temperatures, $\Delta\theta_{water}$ is the temperature drop of the water at rated output, $v_{radiator}$ and $v_{loop}$ are the water volumes of the radiators and the loop per unit of rated output, $m_{iron}$ is the iron mass of the radiators per unit of rated output, and $c_{water} = 4.19$~MJ/(m$^3$K) and $c_{iron} = 450$~J/(kg\,K) are the volumetric heat capacity of water and the specific heat capacity of cast iron. Heat flows to neighboring zones do not enter Eq. \eqref{eq:rated_output}, since the neighbors are heated as well.

We integrate the radiators and the loop at the same 1-min step as the zones. Within each step, the valves set the inflow from the current temperatures, the radiator temperatures advance explicitly, and the supply temperature advances implicitly, since the small water volume of the pipes reacts within a minute. The zones then receive the radiator output $\Phi_{radiator}$ of the step.

\subsection{Internal Gains}

The diaries set the internal gains $\Phi_{internal}$ of Eqs. \eqref{eq:air_node}, \eqref{eq:phi_m} and \eqref{eq:phi_st} for the two zones of each apartment. Members at home and awake heat the day zone, and members asleep heat the night zone:

\begin{flalign}
&\Phi_{internal,day} = P_{base} \frac{A_{f,day}}{A_{f,day} + A_{f,night}} + P_{awake} N_{awake} + P_{active}\, \delta_{awake} && \label{eq:gains_day} \\
&\Phi_{internal,night} = P_{base} \frac{A_{f,night}}{A_{f,day} + A_{f,night}} + P_{asleep} N_{asleep} && \label{eq:gains_night}
\end{flalign}

where $P_{base}$ is the constant heat output of appliances that run continuously, such as the refrigerator, $A_{f,day}$ and $A_{f,night}$ are the floor areas of the two zones, $N_{awake}$ and $N_{asleep}$ are the numbers of members at home and awake or asleep, $P_{awake}$ and $P_{asleep}$ are the sensible heat outputs of a person at rest when awake and asleep \cite{ashrae_fundamentals_2021}, and $\delta_{awake}$ equals one while at least one member is at home and awake. The term $P_{active}$ represents the heat from cooking, lighting and electronics while the household is active. We set $P_{active}$ so that the internal gains, averaged over time and over the household mix, match the standard value $q_{internal}$ of the TABULA calculation method \cite{loga_tabula_method_2013}:

\begin{flalign}
&P_{active} = \frac{q_{internal} \left( A_{f,day} + A_{f,night} \right) - P_{base} - P_{awake} \bar{N}_{awake} - P_{asleep} \bar{N}_{asleep}}{\bar{\delta}_{awake}} && \label{eq:gains_calibration}
\end{flalign}

where $q_{internal}$ is the internal heat gain per floor area, and the bars denote means over all diary days, weighted by the shares of the household types and the survey weights.

\subsection{Parameters}

Table \ref{tab:thermal_params} lists the parameters of the thermal model of the case study building. We represent the cellar as a boundary at the constant ground temperature $\theta_g$ of 10~$^\circ$C, close to the annual mean outdoor temperature of 10.4~$^\circ$C in the typical-year weather for Vienna \cite{lawrie_tmyx_2022}, following the steady-state part of ISO 13370 \cite{iso_13370_2017}. For the roof and the floor above the cellar, TABULA gives effective U-values, which add a resistance of 0.3~m$^2$K/W for the unheated attic and cellar to the top and cellar ceilings. The new windows of the renovated envelope lower the solar transmittance of the glazing from 0.75 \cite{loga_tabula_method_2013} to 0.60 \cite{vff_windows_2021} and move the building from the high to the medium airtightness class of TABULA. TABULA adds an infiltration rate of 0.4~h$^{-1}$ in the high and 0.2~h$^{-1}$ in the medium class to a use-related air change rate of 0.4~h$^{-1}$, on a reference room height of 2.5~m \cite{loga_tabula_method_2013}. Scaled to the volume of our 3.2~m stories, this gives air change rates of 0.625~h$^{-1}$ for the original and 0.47~h$^{-1}$ for the renovated building. The party wall U-value and the day-night partition conductance follow from ISO 6946 for plastered brick walls of 30~cm \cite{iso_6946_2017}.

\begin{table}[H]
\centering
\small
\caption{Thermal Model Parameters of the Case Study Building}
\label{tab:thermal_params}
\setlength{\tabcolsep}{3.8pt}
\begin{tabular}{@{}llll@{}}
\toprule
Parameter & Symbol & Value & Source \\
\midrule
\textit{Zone} & & & \\
\quad Mass heat capacity per floor area & $C_m/A_f$ & 1,100 kJ/(m$^2$K) & Calibrated (\ref{app:eplus}) \\
\quad Effective mass area ratio & $A_m/A_f$ & 4.4 & Calibrated (\ref{app:eplus}) \\
\quad Air node heat capacity per floor area & $C_a/A_f$ & 10 kJ/(m$^2$K) & \cite{iso_52016_1_2017} \\
\quad Air change rate (original / renovated) & $n_{ve}$ & 0.625 / 0.47 h$^{-1}$ & \cite{loga_tabula_method_2013} \\
\midrule
\textit{Building} & & & \\
\quad Party wall U-value & $U_{pw}$ & 1.5 W/(m$^2$K) & \cite{iso_6946_2017} \\
\quad Slab coupling per floor area & $h_{sl}$ & 2.0 W/(m$^2$K) & Calibrated (\ref{app:eplus}) \\
\quad Day-night partition conductance & $H_{dn}$ & 30 W/K & \cite{iso_6946_2017} \\
\quad Ground temperature & $\theta_g$ & 10 $^\circ$C & \cite{iso_13370_2017, lawrie_tmyx_2022} \\
\midrule
\textit{Solar and sky} & & & \\
\quad Glazing solar transmittance (original / renovated) & $g$ & 0.75 / 0.60 & \cite{loga_tabula_method_2013, vff_windows_2021} \\
\quad Glazed share of window opening & $F_F$ & 0.7 & \cite{loga_tabula_method_2013} \\
\quad Shading factor & $F_{sh}$ & 0.6 & \cite{loga_tabula_method_2013} \\
\quad Non-normal incidence factor & $F_w$ & 0.9 & \cite{iso_13790_2008} \\
\quad Solar absorptance & $\alpha$ & 0.6 & \cite{iso_52016_1_2017} \\
\quad Ground albedo & $\rho_g$ & 0.2 & \cite{iso_52010_1_2017} \\
\quad External surface resistance & $R_{se}$ & 0.04 m$^2$K/W & \cite{iso_6946_2017} \\
\quad External radiative coefficient & $h_r$ & 4.5 W/(m$^2$K) & \cite{iso_13790_2008} \\
\quad Outdoor air to sky temperature difference & $\Delta\theta_{er}$ & 11 K & \cite{iso_13790_2008} \\
\bottomrule
\end{tabular}
\end{table}

Table \ref{tab:heating_params} lists the parameters of the heating system. With a proportional band $\Delta\theta_{substation}$ of 2~K, the supply temperature settles at most 2~K below the heating curve while the substation runs below its capacity, within the $\pm$3~K that EN 12098-1 permits for weather-compensated controllers \cite{en_12098_1_2022}. The radiators are rated at supply and return temperatures of 90 and 70~$^\circ$C, the design temperatures of older radiator systems \cite{ostergaard_lowtemp_2022}, and a room temperature of 20~$^\circ$C, so that the rated difference between the mean water and room temperatures is 60~K. The radiator margin $f_{radiator}$ adds 16~W/m$^2$ on average to the design heat load of 108~W/m$^2$, slightly below the reheat allowance of 20~W/m$^2$ that \"ONORM H 7500-1 sets for a heavy building recovering from a 2~K setback within 3~h \cite{oenorm_h7500_1_2015}. The radiators contain 10~L of water and 60~kg of iron per kW of rated output, within the range of cast-iron column radiators in manufacturer catalogues \cite{viadrus_castiron_2016}, and the loop adds 4~L/kW. The resulting 14~L/kW of the whole system is within the 11.2 to 16.0~L/kW that VDI 2035 gives for cast-iron radiator systems at supply temperatures between 80 and 105~$^\circ$C \cite{reflex_vdi2035_2024}. With these parameters, a radiator in our model has a time constant of about 50~min.

\begin{table}[H]
\centering
\small
\caption{Heating System Parameters of the Case Study Building}
\label{tab:heating_params}
\setlength{\tabcolsep}{2pt}
\begin{tabular}{@{}llll@{}}
\toprule
Parameter & Symbol & Value & Source \\
\midrule
\textit{Heating curve} & & & \\
\quad Maximum supply temperature & $\theta_{supply}^{max}$ & 90 $^\circ$C & \cite{egenius_fernwaerme_wien} \\
\quad Minimum supply temperature & $\theta_{supply}^{min}$ & 63 $^\circ$C & \cite{egenius_fernwaerme_wien} \\
\quad Design outdoor temperature & $\theta_e^{min}$ & $-12$ $^\circ$C & \cite{wien_energie_tabfw_2025} \\
\quad Heating threshold temperature & $\theta_e^{max}$ & 16 $^\circ$C & \cite{jangsten_radiator_2016} \\
\midrule
\textit{Substation and loop} & & & \\
\quad Substation capacity & $\Phi_{substation}^{max}$ & 86.5 kW & \cite{wien_energie_tabfw_2025} \\
\quad Substation proportional band & $\Delta\theta_{substation}$ & 2 K & \cite{en_12098_1_2022} \\
\quad Loop water content & $v_{loop}$ & 4 L/kW & \cite{reflex_vdi2035_2024} \\
\midrule
\textit{Radiators} & & & \\
\quad Design indoor temperature & $\theta_i^{design}$ & 20 $^\circ$C & \cite{oenorm_h7500_1_2015} \\
\quad Radiator sizing margin & $f_{radiator}$ & 1.15 & \cite{oenorm_h7500_1_2015} \\
\quad Radiator exponent & $n$ & 1.3 & \cite{en_442_2014, ostergaard_singlefamily_2016} \\
\quad Rated mean water-room temperature difference & $\Delta\theta_{rated}$ & 60 K & \cite{ostergaard_lowtemp_2022} \\
\quad Water temperature drop at rated output & $\Delta\theta_{water}$ & 20 K & \cite{ostergaard_lowtemp_2022} \\
\quad Radiator water content & $v_{radiator}$ & 10 L/kW & \cite{viadrus_castiron_2016} \\
\quad Radiator iron mass & $m_{iron}$ & 60 kg/kW & \cite{viadrus_castiron_2016} \\
\midrule
\textit{Valves} & & & \\
\quad Valve proportional band & $\Delta\theta_{valve}$ & 2 K & \cite{en_215_2019} \\
\quad Valve setpoint, living room (original / renovated) & $\theta_{valve}^{set}$ & 20.54 / 20.12 $^\circ$C & Calibrated (Section \ref{sec:CaseHouseholds}) \\
\quad Valve setpoint, bedroom (original / renovated) & $\theta_{valve}^{set}$ & 18.40 / 18.10 $^\circ$C & Calibrated (Section \ref{sec:CaseHouseholds}) \\
\bottomrule
\end{tabular}
\end{table}

Table \ref{tab:occupant_params} lists the room targets and the parameters of the internal gains of Eqs. \eqref{eq:gains_day}--\eqref{eq:gains_calibration}. Since the Vienna sample of the time-use survey contains too few households of some types, we take the households from all of Austria. We keep the households with one weekday and one weekend diary from October 2022 to January 2023 and exclude those whose weekday diary falls on a sick day or holiday, which leaves 990 households. EU-SILC counts 311,000 households in municipal housing in Austria, 222,000 of them in Vienna \cite{statistik_austria_wohnen_2020}.

\begin{table}[H]
\centering
\small
\caption{Occupant Parameters of the Case Study}
\label{tab:occupant_params}
\begin{tabular}{llll}
\toprule
Parameter & Symbol & Value & Source \\
\midrule
\textit{Room targets} & & & \\
\quad Living room target temperature & $\theta_{target,day}$ & 20 $^\circ$C & \cite{umweltberatung_raumtemperatur} \\
\quad Bedroom target temperature & $\theta_{target,night}$ & 18 $^\circ$C & \cite{umweltberatung_raumtemperatur, who_housing_2018} \\
\midrule
\textit{Internal gains} & & & \\
\quad Heat output of a person awake at rest & $P_{awake}$ & 70 W & \cite{ashrae_fundamentals_2021} \\
\quad Heat output of a person asleep & $P_{asleep}$ & 50 W & \cite{ashrae_fundamentals_2021} \\
\quad Constant appliance heat output & $P_{base}$ & 40 W & \cite{bittermann_stromgastagebuch_2018} \\
\quad Internal heat gains per floor area & $q_{internal}$ & 3 W/m$^2$ & \cite{loga_tabula_method_2013} \\
\quad Heat gain from household activity & $P_{active}$ & 50 W & Calibrated (Eq. \eqref{eq:gains_calibration}) \\
\bottomrule
\end{tabular}
\end{table}

\subsection{Simulation Setup}

All simulations start with two days of warm-up on 3 and 4 January, in which the building temperatures settle from their initial values, and we evaluate the results from 20:00 on 4 January, so that they include the pre-heating of M3 before the first event. In the scenarios with time-use occupancy, the samples rotate the households through the 16 apartments, so that each household type lives in each apartment in proportion to its share, which requires a multiple of 16 samples. With 512 samples, or 32 rotations, halving the number of samples changes the mean results per household type by less than 3\%.

We implement the model in Python and solve the linear programs of M3 with HiGHS \cite{huangfu_highs_2018} through SciPy \cite{virtanen_scipy_2020}. A simulation of M0 to M3 for one building over the 16 days takes about 45~s on one core. We run the simulations in parallel on a workstation with an AMD Ryzen Threadripper PRO 5975WX processor (32 cores, 64 threads) and 512~GB of RAM.

\section{Evaluation Metrics}\label{app:metrics}

This appendix gives the formulas of the metrics in Section \ref{sec:Metrics}. Building-level metrics use the substation heat $\Phi_{substation,t}$ of the full model, and apartment-level metrics use the heat that the water brings into the radiators of apartment $a$, $\Phi_{water,a,t}$, summed over its two zones. The superscript $baseline$ marks the values of M0, and all sums run over the set $\mathcal{T}$ of steps in the study period.

The operator pays the heat generation cost for the heat, and the residents pay a tariff with an energy price $\pi_{energy}$ and a monthly charge $\pi_{area}$ per floor area:

\begin{flalign}
&C_{operator} = \sum_{t \in \mathcal{T}} \lambda_t\, \Phi_{substation,t}\, \Delta t && \label{eq:cost_operator} \\
&C_{residents} = \pi_{energy} \sum_{t \in \mathcal{T}} \Phi_{substation,t}\, \Delta t + \pi_{area} A_{building} D_{period} && \label{eq:cost_residents}
\end{flalign}

where $A_{building}$ is the heated floor area of the building and $D_{period}$ is the length of the study period in months. We use the 2025/26 tariff of Wien Energie, with $\pi_{energy}$ of 101.41~EUR/MWh after a one-off discount of 37\% and $\pi_{area}$ of 0.46~EUR per m$^2$ and month, both including VAT \cite{wien_energie_preisbescheid_2025}. The residents pay these prices, while the heat generation cost of the operator is without VAT. Since this flat tariff does not change over time, the residents save only through the heat a measure avoids, while the operator also saves by moving heat out of expensive hours. We therefore also test a dynamic tariff, in which the residents pay the heat generation cost for their heat and a fixed charge $C_{fixed}$ for the other costs of supply, the marginal-cost pricing of district heating \cite{lygnerud_price_models_2024, difs_marginal_cost_2009}:

\begin{flalign}
&C_{residents}^{dynamic} = \sum_{t \in \mathcal{T}} \lambda_t\, \Phi_{substation,t}\, \Delta t + C_{fixed} + \pi_{area} A_{building} D_{period} && \label{eq:cost_residents_dynamic} \\
&C_{fixed} = \pi_{energy} \sum_{t \in \mathcal{T}} \Phi_{substation,t}^{baseline}\, \Delta t - C_{operator}^{baseline} && \label{eq:fixed_charge}
\end{flalign}

Eq. \eqref{eq:fixed_charge} sets the fixed charge so that the residents pay the same under both tariffs in M0, which gives 1,104~EUR in the original and 357~EUR in the renovated building over the study period, or 63.7~EUR per MWh of the heat in M0. Since $C_{fixed}$ is the same for all measures, the cost reduction of the residents at this tariff equals that of the operator. The bills split the heat cost of the building 70\% by consumption and 30\% by floor area, and $C_{fixed}$ by floor area. The two rebates pay apartment $a$ a share of the cost reduction of the operator:

\begin{flalign}
&R_a^{equal} = \frac{1}{N} \left( C_{operator}^{baseline} - C_{operator} \right) && \label{eq:rebate_equal} \\
&R_a^{comfort} = \frac{L_a}{\sum_{a'} L_{a'}} \left( C_{operator}^{baseline} - C_{operator} \right) && \label{eq:rebate_comfort} \\
&L_a = \max\Big\{ 0, \sum_{t \in \mathcal{T}} \Big( \delta_{awake,a,t} \left[ \theta_{target,day} - \theta_{op,day,a,t} \right]^+ && \nonumber \\
&\hspace{2.4cm} + \delta_{asleep,a,t} \left[ \theta_{target,night} - \theta_{op,night,a,t} \right]^+ \Big) \Delta t - L_a^{baseline} \Big\} && \label{eq:comfort_loss}
\end{flalign}

where $L_a$ is the comfort loss of apartment $a$ in K$\cdot$h, $[x]^+ = \max\{0, x\}$, $\theta_{target,day}$ and $\theta_{target,night}$ are the room targets of 20 and 18~$^\circ$C, and $L_a^{baseline}$ is the same sum in M0. With constant occupancy, all rooms count as in use, with $\delta_{awake} = \delta_{asleep} = 1$. For the rebates that share the total of the flat tariff (Figure \ref{fig:types}, top), the cost reduction of the residents at the flat tariff, $C_{residents}^{baseline} - C_{residents}$, takes the place of that of the operator. We report all costs as reductions against M0.

We measure flexibility as the reduction in the heat that the building takes from the network during events:

\begin{flalign}
&\Delta Q_{event} = \sum_{t : e_t = 1} \left( \Phi_{substation,t}^{baseline} - \Phi_{substation,t} \right) \Delta t && \label{eq:flex_event}
\end{flalign}

Comfort violations count the 15-min steps in which a room in use is below its lowest comfort limit:

\begin{flalign}
&N_{violation,a} = \sum_{t \in \mathcal{T}} \max\Big\{ \delta_{awake,a,t}\, \mathbf{1}\left[ \theta_{op,day,a,t} < \theta_{event,day}^{min} \right], && \nonumber \\
&\hspace{2.5cm} \delta_{asleep,a,t}\, \mathbf{1}\left[ \theta_{op,night,a,t} < \theta_{event,night}^{min} \right] \Big\} && \label{eq:violations}
\end{flalign}

where $\mathbf{1}[\cdot]$ equals one if its condition is true and zero otherwise, $\theta_{event,day}^{min}$ and $\theta_{event,night}^{min}$ are the lowest comfort limits $\theta_{event}^{min}$ of the living room and the bedroom (\ref{app:measures}), and $\delta_{asleep,a,t}$ equals one while at least one member of apartment $a$ is asleep. A step counts once even if both rooms are too cold. We report the mean over the household samples for each apartment. In the scenarios with constant occupancy, the rooms in use follow the same household samples as in the scenarios with time-use occupancy, which we apply only to this count.

At the apartment level, the load reduction during events follows Eq. \eqref{eq:flex_event} with $\Phi_{water,a,t}$ in place of $\Phi_{substation,t}$.

\section{Event and Measure Settings}\label{app:measures}

Table \ref{tab:measure_settings} lists the settings of the event rule and of the measures, with the temperatures of the measures for the living rooms. For bedrooms, these temperatures are 2~K lower, except for unused rooms. We set the planning window of M3 to $D_{plan}^{pre} = 6$~h before each event, the shortest window that reaches 95\% of the largest operator saving in both envelopes in a sweep over windows of 4, 6, 8 and 12~h and of the event duration. With time-use occupancy, unused living rooms and bedrooms may both cool to $\theta_{unused}^{min} = 16$~$^\circ$C during events, the lower end of the bedroom range that DIE UMWELTBERATUNG recommends \cite{umweltberatung_raumtemperatur}. The lowest room temperature during an event follows the lower limit of category III of EN 16798-1, and the pre-heating limit stays 1~K below its upper limit of 25~$^\circ$C \cite{en_16798_1_2019}.

\begin{table}[H]
\centering
\small
\caption{Settings of the Demand Response Events and Measures}
\label{tab:measure_settings}
\begin{tabular}{lll}
\toprule
Parameter & Symbol & Value \\
\midrule
\textit{DR events} & & \\
\quad Share of the most expensive steps & $s_{event}$ & 0.2 \\
\quad Price tolerance & $\Delta\lambda^{tol}$ & 0.5 EUR/MWh \\
\quad Longest gap merged into an event & $D^{gap}$ & 1 h \\
\quad Shortest event & $D^{min}$ & 30 min \\
\midrule
\textit{Cap (M1)} & & \\
\quad Supply temperature cap during events (original / renovated) & $\theta_{supply}^{cap}$ & 65 / 30 $^\circ$C \\
\midrule
\textit{Comfort limits (M2, M3)} & & \\
\quad Lowest room temperature during an event & $\theta_{event}^{min}$ & 18 $^\circ$C \\
\quad Lowest temperature of unused rooms during an event & $\theta_{unused}^{min}$ & 16 $^\circ$C \\
\quad Lower comfort limit outside events & $\theta_{room}^{min}$ & 19.6 $^\circ$C \\
\midrule
\textit{Smart valve heads (M2, M3)} & & \\
\quad Proportional band of a smart valve head & $\Delta\theta_{smart}$ & 0.5 K \\
\midrule
\textit{Plan per apartment (M3)} & & \\
\quad Comfort margin & $\Delta\theta_{guard}$ & 0.2 K \\
\quad Recovery duration after an event & $D_{recovery}$ & 2 h \\
\quad Penalty on changes in the planned heat & $c_{ramp}$ & $5 \times 10^{-7}$ EUR/W \\
\quad Pre-heating limit & $\theta_{preheat}$ & 24 $^\circ$C \\
\quad Planning window before an event & $D_{plan}^{pre}$ & 6 h \\
\quad Planning window after an event & $D_{plan}^{post}$ & 4 h \\
\quad Look-ahead beyond the window & $D_{carry}$ & 24 h \\
\quad Setpoint offset above the plan & $\Delta\theta_{plan}$ & 0.25 K \\
\bottomrule
\end{tabular}
\end{table}

For M1, a sweep in steps of 5~K gives a cap of 65~$^\circ$C for the original building and 30~$^\circ$C for the renovated building. In the original building, the coldest living room reaches 18.4~$^\circ$C at a cap of 65~$^\circ$C and falls to 17.4~$^\circ$C at 60~$^\circ$C. In the renovated building, it reaches 17.97~$^\circ$C at 30~$^\circ$C, within the tolerance of 0.1~K, and 17.05~$^\circ$C at 25~$^\circ$C. The renovated building heats with radiators sized for the heat loss of the original envelope, which keep its rooms close to 18~$^\circ$C even at a supply temperature of 30~$^\circ$C. Without any heating during the events, its coldest living room would fall to 15.7~$^\circ$C. A cap of 30~$^\circ$C assumes that the substation heats the domestic hot water in a separate circuit.

For M3, the matrices $\mathbf{A}_a$ to $\mathbf{E}_a$ come from the Crank-Nicolson scheme at $\Delta t$, and the plan keeps the mass temperatures of the neighboring zones at their values at its start. The maximum heat $\Phi_{zone,z,t}^{max}$ is the output of Eq. \eqref{eq:rad_output} with the mean water temperature $\Delta\theta_{water}/2$ below the supply setpoint of the heating curve and the room at $\theta_i^{design}$. The plan thus sees neither the loop nor the substation. After an event, the lower limit $\theta_{room,z,t}^{min}$ rises linearly from $\theta_{event}^{min}$ to $\theta_{room}^{min}$ over $D_{recovery}$ hours, so that the plan does not reheat the rooms inside the event. To value the heat that the plan leaves stored in the building, the program looks beyond the window until the next plan starts, for at most $D_{carry}$, at the mean heat generation cost of these steps. With one price over this look-ahead, the plan gains nothing from heating after its window and only stores heat before and during the event.

Within the window and outside events, the heads follow the plan with a setpoint a small offset above the planned operative temperature:

\begin{flalign}
&\theta_{valve,z,t}^{set} = \theta_{op,z,t}^{plan} + \Delta\theta_{plan} && \forall t \in \mathcal{T}_\varepsilon^{plan} : e_t = 0 && \label{eq:plan_setpoint}
\end{flalign}

and the band $\Delta\theta_{smart}$, which keeps the valve half open at the planned temperature. With time-use occupancy, the heads keep the setpoint of M2 or of the plan, whichever is warmer, so that a room can reheat before its occupants return.

\section{Heat Generation Cost}\label{app:price}

We run the district heating supply dispatch model of the Hotmaps toolbox \cite{hartner_hotmaps_dispatch_2019} at 15-min resolution with the Austrian day-ahead electricity price \cite{energy_charts_price}, the monthly gas price at the TTF hub \cite{worldbank_commodity}, to which we add 1.5~EUR/MWh for the Austrian hub, and a CO$_2$ price of 75.36~EUR/t \cite{ec_cbam_price}. We replace the plants of the Hotmaps input with those of Vienna's network in the winter 2025/26, with 880~MW of gas-fired combined heat and power, 1,110~MW of gas peak boilers, 230~MW of waste incineration, 200~MW of industrial waste heat and smaller biomass and heat pump plants \cite{stadt_wien_energie_zahlen_2025}. The network supplies 6.0~TWh of heat per year, the heat sales of Wien Energie in 2025 \cite{wien_energie_heat_sales_2025}. We distribute this demand over the days of the study period with a degree-day relation fitted to the demand profile of Hotmaps, so that the demand follows the outdoor temperature of the period, and within each day with the hourly profile of Hotmaps.

\end{document}